\documentclass[lettersize,journal]{IEEEtran}
\usepackage{amsmath,amsfonts}
\usepackage{algorithmic}
\usepackage{algorithm}
\usepackage{array}
\usepackage[caption=false,font=normalsize,labelfont=sf,textfont=sf]{subfig}
\usepackage{textcomp}
\usepackage{stfloats}
\usepackage{url}
\usepackage{verbatim}
\usepackage{graphicx}
\usepackage{cite}
\usepackage{amsmath,bm}
\usepackage{booktabs}    
\usepackage{multirow}    
\usepackage{array}       
\usepackage{graphicx}    
\usepackage{caption}     
\usepackage{amssymb}
\usepackage{makecell}
\usepackage{caption}
\usepackage{nicematrix}
\usepackage{hhline}
\usepackage{amsthm}
\usepackage{mathtools}
\usepackage{threeparttable}
\usepackage{amsmath}
\usepackage{caption}
\usepackage{amsmath}
\newcommand{\junit}{\mathrm{j}}

\usepackage{tikz}
\usetikzlibrary{
	arrows.meta,
	positioning,
	fit,
	calc
}
\tikzset{
	conn/.style={-{Stealth[scale=0.8]}, thick},
	block/.style={draw, thick, text centered, fill=blue!10},
	rfc/.style={draw, thick, text centered, fill=green!10},
	phase/.style={draw, thick, text centered, fill=orange!5},
	antenna/.style={draw, thick, text centered, fill=red!10},
	ue/.style={draw, thick, text centered, fill=gray!10},
	dot/.style={circle, fill, inner sep=1.5pt}
} 
\usepackage{tikz}
\usepackage{amsmath,amssymb}
\usetikzlibrary{
	positioning,
	fit,
	arrows.meta,
	calc,
	shapes.geometric
}

\tikzset{
	>=Stealth,
	block/.style={
		draw,
		rectangle,
		align=center,
		minimum width=1.8cm,
		minimum height=1.2cm,
		text width=1.5cm,
		fill=blue!30
	},
	rfc/.style={
		draw,
		rectangle,
		align=center,
		minimum width=1.2cm,
		minimum height=0.6cm,
		fill=blue!15
	},
	phase/.style={
		draw,
		rectangle,
		align=center,
		minimum width=1.0cm,
		minimum height=0.8cm,
		fill=blue!5
	},
	antenna/.style={
		draw,
		rectangle,
		align=center,
		minimum width=1.2cm,
		minimum height=1.0cm,
		fill=gray!20
	},
	ue/.style={
		draw,
		rectangle,
		align=center,
		minimum width=1.0cm,
		minimum height=0.6cm
	},
	conn/.style={
		->,
		thick,
		black
	},
	dashconn/.style={
		->,
		thick,
		black,
		dashed
	},
	dot/.style={
		circle,
		fill=red,
		minimum size=3pt,
		inner sep=0pt,
		outer sep=0pt
	}
}

\begin{document}

\title{Constructions of Flexible 2D Sparse Golay Complementary Array Sets for  Omnidirectional Transmission in Massive MIMO Systems}

\author{Mengrui Zhu,~Weiqiong Wang,~Hongsheng Zhang,~Hui Zhang~}



\maketitle

\begin{abstract} 
		Two-dimensional (2D) sparse Golay complementary array sets (SGCASs) are employed as precoding matrices to enable omnidirectional transmission in massive multiple-input multiple-output (MIMO) systems with uniform rectangular arrays (URAs). In most existing direct constructions of 2D SGCASs, at least one of the two dimensions is constrained to a power-of-two length, which restricts their applicability to diverse URA configurations. To overcome this limitation, four direct construction frameworks based on restricted generalized Boolean functions (RGBFs) are proposed. These frameworks generate 2D SGCASs with sizes \(L_1 \times (3\cdot 2^{n-2})\), \(L_1 \times (5\cdot 2^{n-3})\), \(L_1 \times (11\cdot 2^{n-4})\), and \(L_1 \times (13\cdot 2^{n-4})\), respectively, where \(L_1 = 2^{m-1} + \sum_{\alpha=1}^{k-1} d_\alpha 2^{\pi(m_1-k+\alpha)-1} + d_0 2^v\). In these constructions, the row length \(L_1\) admits a flexible arithmetic form, while the column lengths extend beyond the conventional power-of-two constraint by incorporating 4-phase Golay numbers. Moreover, by adjusting the parameter \(\gamma\), which governs the number of restricted variables, the sparsity level \((2^\gamma-1)/2^\gamma\) becomes tunable. Consequently, the proposed constructions are applicable to both the fully-connected structure (FCS) and the partially-connected structure (PCS). Simulation results demonstrate that the constructed SGCASs achieve ideal omnidirectional coverage and exhibit superior bit-error-rate (BER) performance relative to existing benchmark schemes.
\end{abstract}


\section{Introduction}
\IEEEPARstart{I}{n} massive multiple-input multiple-output (MIMO) systems, a base station (BS) equipped with a large number of antennas serves multiple user equipments (UEs) simultaneously\cite{Larsson2014}, where the reliable delivery of common information to all UEs is a fundamental requirement. In practice, however, accurate channel state information (CSI) is often difficult to obtain, which renders conventional directional beamforming infeasible. To ensure that all UEs within the cell can receive the common information, the BS must transmit in all directions \cite{Meng2016}, thus motivating the design of omnidirectional precoding (OP) matrices. Two-dimensional (2D) Golay complementary array sets (GCASs), owing to their ideal aperiodic autocorrelation properties, have been identified as effective precoding matrices for achieving omnidirectional transmission in massive MIMO systems equipped with uniform rectangular arrays (URAs) \cite{Li2021}. Consequently, the array size of a 2D GCAS directly determines the URA configuration it can support, making the construction of GCASs with flexible dimensions a key issue in OP design.

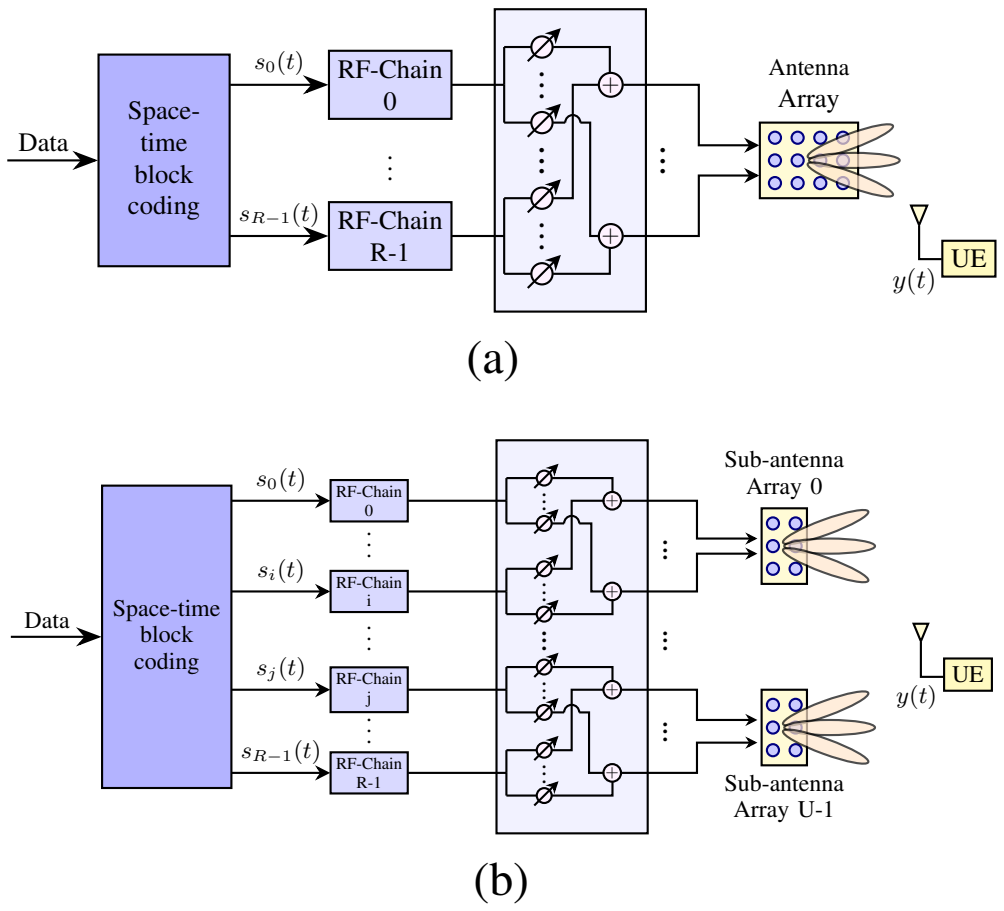
\begin{figure}[t]
	\centering
	\begin{minipage}{\linewidth}
		\centering
		\begin{tikzpicture}[
			node distance=0.6cm and 0.8cm,
			scale=0.5,
			transform shape
			]
			\node[block, minimum width=1.6cm, minimum height=2.8cm] (stbcA) {Space-time\\block coding};
			\draw[->] (stbcA.west) ++(-1.2,0) -- (stbcA.west) node[pos=0.4, above] {Data};
			
			\node[rfc, right=1.3cm of stbcA.east, anchor=west, yshift=1.0cm] (rfA0) {RF-Chain \\ 0};
			\node[rfc, right=1.3cm of stbcA.east, anchor=west, yshift=-1.0cm] (rfAR) {RF-Chain \\ R-1};
			\node at ($(rfA0)!0.5!(rfAR)$) {$\vdots$};
			
			\node[phase, draw, inner sep=8pt, outer sep=0pt,
			minimum width=2cm, minimum height=4cm,
			right=3.5cm of stbcA.east, anchor=west] (psA0) {};
			\draw[-] (rfA0.east) -- ++(0.69, 0) coordinate (end);
			\draw (end) -- ++(0, 0.5) coordinate (end1);
			\draw (end) -- ++(0, -0.5) coordinate (end2);
			\draw[-] (end1) -- ++(0.5, 0) coordinate (end3);
			\draw[-] (end2) -- ++(0.5, 0) coordinate (end4);
			\draw (end3) node[circle,draw,fill=blue!5!magenta!5!white,
			minimum size=8pt,inner sep=0pt] (p1) {};
			\draw[-{Stealth[length=1mm,width=1mm]}] ($(p1.225)!-0.4!(p1.45)$) -- ($(p1.225)!1.7!(p1.45)$);
			\draw (end4) node[circle,draw,fill=blue!5!magenta!5!white,
			minimum size=8pt,inner sep=0pt] (p2) {};
			\draw[-{Stealth[length=1mm,width=1mm]}] ($(p2.225)!-0.4!(p2.45)$) -- ($(p2.225)!1.7!(p2.45)$);
			\node at ($(p1.center)!0.4!(p2.center)$) {\textbf{\small $\vdots$}};
			\draw[-] (p1.east) -- ++(0.75, 0) -- ++(0, -0.35);
			\path (rfA0.east) -- ++(2.1, 0) node[circle,draw,fill=blue!5!magenta!5!white,
			minimum size=8pt,inner sep=0pt] (a1) {\scalebox{0.88}{$+$}};
			\draw[-] (p2.east) -- ++(0.16, 0) coordinate (end5);
			\draw (end5.east) arc (180:0:0.1)coordinate (end6);
			
			\draw[-] (rfAR.east) -- ++(0.69, 0) coordinate (end);
			\draw (end) -- ++(0, 0.5) coordinate (end1);
			\draw (end) -- ++(0, -0.5) coordinate (end2);
			\draw[-] (end1) -- ++(0.5, 0) coordinate (end3);
			\draw[-] (end2) -- ++(0.5, 0) coordinate (end4);
			\draw (end3) node[circle,draw,fill=blue!5!magenta!5!white,
			minimum size=8pt,inner sep=0pt] (p3) {};
			\draw[-{Stealth[length=1mm,width=1mm]}] ($(p3.225)!-0.4!(p3.45)$) -- ($(p3.225)!1.7!(p3.45)$);
			\draw (end4) node[circle,draw,fill=blue!5!magenta!5!white,
			minimum size=8pt,inner sep=0pt] (p4) {};
			\draw[-{Stealth[length=1mm,width=1mm]}] ($(p4.225)!-0.4!(p4.45)$) -- ($(p4.225)!1.7!(p4.45)$);
			\node at ($(p3.center)!0.4!(p4.center)$) {\textbf{\small $\vdots$}};
			\draw[-](p4.east) -- ++(0.75, 0) -- ++(0, 0.35);
			\path (rfAR.east) -- ++(2.1, 0) node[circle,draw,fill=blue!5!magenta!5!white,
			minimum size=8pt,inner sep=0pt] (a2) {\scalebox{0.88}{$+$}};
			\draw[-] (p3.east) -- ++(0.26, 0) -- ++(0, 1.5) -- ++(0.35, 0);
			
			\draw[-](end6.east) -- ++(0.13, 0) -- ++(0, -1.5)-- ++(0.13, 0);
			\node at ($(p2.center)!0.4!(p3.center)$) {\textbf{$\vdots$}} ;
			\node at ($(p2.center)!0.4!(p3.center)+(1.6,0)$) {\textbf{$\vdots$}} ;
			\node[antenna, minimum width=1.3cm, minimum height=1cm, 
			right=1.5cm of psA0.east, fill=yellow!20] (antA) {};
			
			\foreach \row in {1,2,3} {
				\foreach \col in {1,2,3,4} {
					\pgfmathsetmacro{\x}{-0.45 + (\col-1) * 0.3}
					\pgfmathsetmacro{\y}{0.3 - (\row-1) * 0.3}
					\filldraw[fill=blue!20, draw=blue!50!black, thin] 
					($(antA.center) + (\x cm, \y cm)$) circle (0.08cm);
				}
			}
			\filldraw[fill=orange!20, draw=black, thin, opacity=0.7,rotate=20] 
			($(antA.center) + (0.6cm, 0.05cm)$) ellipse (0.6cm and 0.1cm);
			
			\filldraw[fill=orange!20, draw=black, thin, opacity=0.7,rotate=0] 
			($(antA.center) + (0.6cm, 0cm)$) ellipse (0.6cm and 0.1cm);
			
			\filldraw[fill=orange!20, draw=black, thin, opacity=0.7,rotate=-20] 
			($(antA.center) + (0.6cm, -0.05cm)$) ellipse (0.6cm and 0.1cm);
			
			\node[above=0.001cm of antA.north, align=center] {\small Antenna\\Array};
			
			\node[ue, minimum width=0.6cm, minimum height=0.3cm, draw=black, fill=yellow!30, right=1.1cm of antA.east, yshift=-1.3cm] (ueA) {UE};
			\node[isosceles triangle, draw=black, fill=yellow!20, 
			shape border rotate=270, 
			minimum width=0.05cm, minimum height=0.05cm,scale=0.5] (triA)
			at ($(ueA.north west) + (-0.3cm, 0.4cm)$) {};
			\draw[-] (triA) --++ (0, -0.65)--++ (0.3, 0) (ueA.west);
			\node[below=0.7cm of triA.north, align=center] {$\small y(t)$ };
			
			\draw[->] (stbcA.east |- rfA0.west) -- (rfA0.west) node[midway, above] {\small$s_0(t)$};
			\draw[->] (stbcA.east |- rfAR.west) -- (rfAR.west) node[midway, above] {\small{$s_{R-1}(t)$}};
			\draw[-{Stealth[length=1mm, width=1mm]}] (a1.east) --++(1,0)--++(0,-0.8)--++(0.8,0);
			\draw[-{Stealth[length=1mm, width=1mm]}] (a2.east) --++(1,0)--++(0,0.8)--++(0.8,0);
			
		\end{tikzpicture}
	\end{minipage}
	\vspace{0.05cm}
	\par \small (a)
	\vspace{1.2em} 
	
	\begin{minipage}{\linewidth}
		\centering
		\begin{tikzpicture}[
			node distance=0.6cm and 0.8cm,
			scale=0.5,
			transform shape
			]
			\node[block, minimum width=1.6cm, minimum height=4cm] (stbcA) {Space-time\\block coding};
			\draw[->] (stbcA.west) ++(-1.2,0) -- (stbcA.west) node[pos=0.4, above] {Data};
			
			\node[rfc, right=1.3cm of stbcA.east, anchor=west, yshift=1.8cm,scale=0.7] (rfA0) {RF-Chain \\ 0};
			\node[rfc, right=1.3cm of stbcA.east, anchor=west, yshift=0.6cm,scale=0.7] (rfAi) {RF-Chain \\ i};
			\node[rfc, right=1.3cm of stbcA.east, anchor=west, yshift=-0.7cm, scale=0.7] (rfAj) {RF-Chain \\ j};
			\node[rfc, right=1.3cm of stbcA.east, anchor=west, yshift=-1.8cm,scale=0.7] (rfAR) {RF-Chain \\ R-1};
			\node at ($(rfA0)!0.4!(rfAi)$) {\small $\vdots$};
			\node at ($(rfAi)!0.4!(rfAj)$) {\small $\vdots$};
			\node at ($(rfAj)!0.4!(rfAR)$) {\small $\vdots$};
			\draw[-{Stealth[length=1mm, width=1mm]}] (stbcA.east |- rfA0.west) -- (rfA0.west) node[midway, above] {\small$s_0(t)$};
			\draw[-{Stealth[length=1mm, width=1mm]}] (stbcA.east |- rfAi.west) -- (rfAi.west) node[midway, above] {\small$s_i(t)$};
			\draw[-{Stealth[length=1mm, width=1mm]}] (stbcA.east |- rfAj.west) -- (rfAj.west) node[midway, above] {\small$s_j(t)$};
			\draw[-{Stealth[length=1mm, width=1mm]}] (stbcA.east |- rfAR.west) -- (rfAR.west) node[midway, above] {\small{$s_{R-1}(t)$}};
			
			\node[phase, draw, inner sep=8pt, outer sep=0pt,
			minimum width=2cm, minimum height=5.2cm,
			right=3.5cm of stbcA.east, anchor=west] (psA0) {};
			\draw[-] (rfA0.east) -- ++(1.3, 0) coordinate (end);
			\draw (end) -- ++(0, 0.3) coordinate (end1);
			\draw (end) -- ++(0, -0.3) coordinate (end2);
			\draw[-] (end1) -- ++(0.5, 0) coordinate (end3);
			\draw[-] (end2) -- ++(0.5, 0) coordinate (end4);
			\draw (end3) node[circle,draw,fill=blue!5!magenta!5!white,
			minimum size=8pt,inner sep=0pt,scale=0.7] (p1) {};
			\draw[-{Stealth[length=0.8mm,width=0.8mm]}] ($(p1.225)!-0.4!(p1.45)$) -- ($(p1.225)!1.8!(p1.45)$);
			\draw (end4) node[circle,draw,fill=blue!5!magenta!5!white,
			minimum size=8pt,inner sep=0pt,scale=0.7] (p2) {};
			\draw[-{Stealth[length=0.8mm,width=0.8mm]}] ($(p2.225)!-0.4!(p2.45)$) -- ($(p2.225)!1.8!(p2.45)$);
			\node at ($(p1.center)!0.4!(p2.center)$) {\scalebox{0.7}{\textbf{\small $\vdots$}}};
			\draw[-] (p1.east) -- ++(0.8, 0) -- ++(0, -0.35);
			\path (rfA0.east) -- ++(2.7, 0) node[circle,draw,fill=blue!5!magenta!5!white,
			minimum size=8pt,inner sep=0pt,scale=0.7] (a1) {$+$};
			\draw[-] (p2.east) -- ++(0.16, 0) coordinate (end5);
			\draw (end5.east) arc (180:0:0.1)coordinate (end6);
			\draw[-] (end6) -- ++(0.16, 0) -- ++(0, -0.9)-- ++(0.2, 0);
			
			\draw[-] (rfAi.east) -- ++(1.3, 0) coordinate (end);
			\draw (end) -- ++(0, 0.3) coordinate (end1);
			\draw (end) -- ++(0, -0.3) coordinate (end2);
			\draw[-] (end1) -- ++(0.5, 0) coordinate (end3);
			\draw[-] (end2) -- ++(0.5, 0) coordinate (end4);
			\draw (end3) node[circle,draw,fill=blue!5!magenta!5!white,
			minimum size=8pt,inner sep=0pt,scale=0.7] (p5) {};
			\draw[-{Stealth[length=0.8mm,width=0.8mm]}] ($(p5.225)!-0.4!(p5.45)$) -- ($(p5.225)!1.8!(p5.45)$);
			\draw (end4) node[circle,draw,fill=blue!5!magenta!5!white,
			minimum size=8pt,inner sep=0pt,scale=0.7] (p6) {};
			\draw[-{Stealth[length=0.8mm,width=0.8mm]}] ($(p6.225)!-0.4!(p6.45)$) -- ($(p6.225)!1.8!(p6.45)$);
			\node at ($(p5.center)!0.4!(p6.center)$) {\scalebox{0.7}{\textbf{\small $\vdots$}}};
			\draw[-] (p5.east) -- ++(0.26, 0) -- ++(0, 0.9) -- ++(0.435, 0);
			\path (rfAi.east) -- ++(2.7, 0) node[circle,draw,fill=blue!5!magenta!5!white,
			minimum size=8pt,inner sep=0pt,scale=0.7] (a3) {$+$};
			\draw[-] (p6.east) -- ++(0.8, 0)-- ++(0, 0.2) ;

			\draw[-] (rfAj.east) -- ++(1.3, 0) coordinate (end);
			\draw (end) -- ++(0, 0.3) coordinate (end1);
			\draw (end) -- ++(0, -0.3) coordinate (end2);
			\draw[-] (end1) -- ++(0.5, 0) coordinate (end3);
			\draw[-] (end2) -- ++(0.5, 0) coordinate (end4);
			\draw (end3) node[circle,draw,fill=blue!5!magenta!5!white,
			minimum size=8pt,inner sep=0pt,scale=0.7] (p7) {};
			\draw[-{Stealth[length=0.8mm,width=0.8mm]}] ($(p7.225)!-0.4!(p7.45)$) -- ($(p7.225)!1.8!(p7.45)$);
			\draw (end4) node[circle,draw,fill=blue!5!magenta!5!white,
			minimum size=8pt,inner sep=0pt,scale=0.7] (p8) {};
			\draw[-{Stealth[length=0.8mm,width=0.8mm]}] ($(p8.225)!-0.4!(p8.45)$) -- ($(p8.225)!1.8!(p8.45)$);
			\node at ($(p7.center)!0.4!(p8.center)$) {\scalebox{0.7}{\textbf{\small $\vdots$}}};
			\draw[-] (p7.east) -- ++(0.8, 0) -- ++(0, -0.35);
			\path (rfAj.east) -- ++(2.7, 0) node[circle,draw,fill=blue!5!magenta!5!white,
			minimum size=8pt,inner sep=0pt,scale=0.7] (a4) {$+$};
			\draw[-] (p8.east) -- ++(0.16, 0) coordinate (end5);
			\draw (end5.east) arc (180:0:0.1)coordinate (end6);
			
			\draw[-] (rfAR.east) -- ++(1.3, 0) coordinate (end);
			\draw (end) -- ++(0, 0.3) coordinate (end1);
			\draw (end) -- ++(0, -0.3) coordinate (end2);
			\draw[-] (end1) -- ++(0.5, 0) coordinate (end3);
			\draw[-] (end2) -- ++(0.5, 0) coordinate (end4);
			\draw (end3) node[circle,draw,fill=blue!5!magenta!5!white,
			minimum size=8pt,inner sep=0pt,scale=0.7] (p3) {};
			\draw[-{Stealth[length=0.8mm,width=0.8mm]}] ($(p3.225)!-0.4!(p3.45)$) -- ($(p3.225)!1.8!(p3.45)$);
			\draw (end4) node[circle,draw,fill=blue!5!magenta!5!white,
			minimum size=8pt,inner sep=0pt,scale=0.7] (p4) {};
			\draw[-{Stealth[length=0.8mm,width=0.8mm]}] ($(p4.225)!-0.4!(p4.45)$) -- ($(p4.225)!1.8!(p4.45)$);
			\node at ($(p3.center)!0.4!(p4.center)$) {\scalebox{0.7}{\textbf{\small $\vdots$}}};
			\draw[-](p4.east) -- ++(0.8, 0) -- ++(0, 0.35);
			\path (rfAR.east) -- ++(2.7, 0) node[circle,draw,fill=blue!5!magenta!5!white,
			minimum size=8pt,inner sep=0pt,scale=0.7] (a2) {{$+$}};
			\draw[-] (p3.east) -- ++(0.26, 0) -- ++(0, 0.8) -- ++(0.43, 0);
			\draw[-](end6.east) -- ++(0.13, 0) -- ++(0, -0.8)-- ++(0.2, 0);
			\node at ($(p6.center)!0.4!(p7.center)$) {\scalebox{0.7}{\textbf{\large$\vdots$}}} ;
			\node at ($(p6.center)!0.4!(p7.center)+(1.6,0)$) {\scalebox{0.7}{\large\textbf{$\vdots$}}} ;
			\node at ($(p6.center)!0.4!(p7.center)+(1.6,1.2)$) {\scalebox{0.7}{\large\textbf{$\vdots$}}} ;
			\node at ($(p6.center)!0.4!(p7.center)+(1.6,-1.2)$) {\scalebox{0.7}{\textbf{\large$\vdots$}}} ;
			\node[antenna, minimum width=0.6cm, minimum height=1cm, 
			right=1.5cm of psA0.east,yshift=1.2cm, fill=yellow!20] (antA1) {};
			
			\foreach \row in {1,2,3} {
				\foreach \col in {1,2} {
					\pgfmathsetmacro{\x}{-0.15 + (\col-1) * 0.3}
					\pgfmathsetmacro{\y}{0.3 - (\row-1) * 0.3}
					\filldraw[fill=blue!20, draw=blue!50!black, thin] 
					($(antA1.center) + (\x cm, \y cm)$) circle (0.08cm);
				}
			}
			\filldraw[fill=orange!20, draw=black, thin, opacity=0.7,rotate=20] 
			($(antA1.center) + (0.6cm, 0.05cm)$) ellipse (0.6cm and 0.1cm);
			
			\filldraw[fill=orange!20, draw=black, thin, opacity=0.7,rotate=0] 
			($(antA1.center) + (0.6cm, 0cm)$) ellipse (0.6cm and 0.1cm);
			
			\filldraw[fill=orange!20, draw=black, thin, opacity=0.7,rotate=-20] 
			($(antA1.center) + (0.6cm, -0.05cm)$) ellipse (0.6cm and 0.1cm);
			
			\node[above=0.001cm of antA1.north, align=center] {\small Sub-antenna\\Array 0};

			\node[antenna, minimum width=0.6cm, minimum height=1cm, 
			right=1.5cm of psA0.east,yshift=-1.2cm, fill=yellow!20] (antA2) {};
			
			\foreach \row in {1,2,3} {
				\foreach \col in {1,2} {
					\pgfmathsetmacro{\x}{-0.15 + (\col-1) * 0.3}
					\pgfmathsetmacro{\y}{0.3 - (\row-1) * 0.3}
					\filldraw[fill=blue!20, draw=blue!50!black, thin] 
					($(antA2.center) + (\x cm, \y cm)$) circle (0.08cm);
				}
			}
			\filldraw[fill=orange!20, draw=black, thin, opacity=0.7,rotate=20] 
			($(antA2.center) + (0.6cm, 0.05cm)$) ellipse (0.6cm and 0.1cm);
			
			\filldraw[fill=orange!20, draw=black, thin, opacity=0.7,rotate=0] 
			($(antA2.center) + (0.6cm, 0cm)$) ellipse (0.6cm and 0.1cm);
			
			\filldraw[fill=orange!20, draw=black, thin, opacity=0.7,rotate=-20] 
			($(antA2.center) + (0.6cm, -0.05cm)$) ellipse (0.6cm and 0.1cm);
			
			\node[below=0.001cm of antA2.south, align=center] {\small Sub-antenna\\Array U-1};
			
			\node[ue, minimum width=0.6cm, minimum height=0.3cm, draw=black, fill=yellow!30, right=1.8cm of antA1.east, yshift=-1.7cm] (ueA) {UE};
			\node[isosceles triangle, draw=black, fill=yellow!20, 
			shape border rotate=270, 
			minimum width=0.05cm, minimum height=0.05cm,scale=0.5] (triA)
			at ($(ueA.north west) + (-0.3cm, 0.4cm)$) {};
			\draw[-] (triA) --++ (0, -0.65)--++ (0.3, 0) (ueA.west);
			\node[below=0.7cm of triA.north, align=center] {$\small y(t)$ };
			
			
			\draw[-{Stealth[length=0.8mm, width=0.8mm]}] (a1.east) --++(1,0)--++(0,-0.5)--++(0.8,0);
			\draw[-{Stealth[length=0.8mm, width=0.8mm]}] (a3.east) --++(1,0)--++(0,0.5)--++(0.8,0);
			\draw[-{Stealth[length=0.8mm, width=0.8mm]}] (a4.east) --++(1,0)--++(0,-0.4)--++(0.8,0);
			\draw[-{Stealth[length=0.8mm, width=0.8mm]}] (a2.east) --++(1,0)--++(0,0.4)--++(0.8,0);
			
		\end{tikzpicture}
	\end{minipage}
	\vspace{0.05cm}
	\par \small (b)
	\caption{Data transmission schematic using omnidirectional precoding: (a) fully-connected structure; (b) partially-connected structure.}
	\label{fig:FCS and PCS}
\end{figure}

2D GCASs were introduced as the two-dimensional extension of Golay complementary sets \cite{Jiang2019}, with the defining property that the sum of the aperiodic autocorrelation functions of all arrays in the set vanishes at any nonzero shift. When the sets contain only two arrays, 2D GCASs reduce to 2D Golay complementary array pairs (GCAPs). Several constructions of 2D GCASs rely on indirect methods—such as concatenation, interleaving, and Kronecker products \cite{Dymond1992, Matsufuji2004,  Wang2021, Jiang2019, Du2024, Priyanshu2026a}, which require existing sequences or arrays as seeds. A significant advance was made by Pai and Chen \cite{Pai2022}, who proposed a direct construction based on 2D generalized Boolean functions (GBFs), generating 2D GCASs of size \(2^m \times 2^n\). This result was subsequently extended to prime-power dimensions \(p^m \times p^n\) \cite{Liu2022}  and further to arbitrary integer bases \(b_1^m \times b_2^n\) \cite{Men2023}. Despite these generalizations, all the aforementioned constructions remained confined to sizes that are exact powers of integers. More recently, Shen et al. \cite{Shen2022}  developed a method based on 2D GBFs to construct 2D GCASs with size \((2^{m-1} + 2^v) \times 2^n\), achieving the first breakthrough in breaking the power-of-two constraint along one dimension. Building on this, Zhao et al. \cite{Zhao2024} presented 2D GCASs of array dimensions \((2^{m-1}+\sum_{\alpha=1}^{k-1}d_\alpha2^{\pi_1(m-k+\alpha)-1}+d_02^v) \times 2^n\) with more flexible parameters. Based on 2D extended generalized Boolean functions, Peng et al. \cite{Peng2024} further generalized the array size to \((b_1^{m-1}+\sum_{\alpha=1}^{k-1}r_\alpha b_1^{\pi_1(m-k+\alpha)-1}+r_0b_1^v) \times b_2^n\). Nevertheless, in all these direct constructions, at least one dimension remains confined to the form of an exact power of an integer.

In parallel with the pursuit of flexible sizes, the analog precoding architecture has also received considerable attention. As illustrated in Fig.~1, two primary architectures are typically considered: the fully-connected structure (FCS), where each radio frequency (RF) chain is connected to all antennas, and the partially-connected structure (PCS), where each RF chain drives only a subset of antennas, resulting in sparse precoding matrices that reduce hardware cost and power consumption. The dense 2D GCASs mentioned above are exclusively suitable for FCS. For PCS, Su et al. \cite{Su2019} constructed sparse matrices by using complementary sequences as diagonal blocks, while Li et al. \cite{Li2021} introduced sparsity into GCAPs via interleaving or concatenation with zero elements. Recently, Priyanshu et al. \cite{Priyanshu2026} proposed a weighing-matrix-based construction with the weighting matrices generated from Golay complementary pairs and their companion pairs. However, these indirect methods rely on existing special sequences or arrays. In 2024, Men and Li \cite{Men2024} developed sparse GCAPs based on 2D restricted generalized Boolean functions (RGBFs), with array sizes of the form \(2^m\), \(10 \cdot 2^m\), or \(26 \cdot 2^m\), and a sparsity of \(1/2\). Subsequently, Pai et al. \cite{Pai2026} formally defined sparse Golay complementary array sets (SGCASs) and extended \cite{Zhao2024} to construct 2D SGCASs of size \((2^{m - 1} + \sum_{\alpha = 1}^{k - 1}d_{\alpha}2^{m - k + \alpha - 1} + d_{0}2^{v}) \times 2^{n}\) with a tunable sparsity, using 2D RGBFs. A careful examination of \cite{Pai2026}, however, reveals that the column dimension remains strictly limited to \(2^n\), which does not fully accommodate the diverse column configurations required in practical URA deployments.

Motivated by this limitation, a two-dimensional truncation-based approach is developed to eliminate the power-of-two restriction along both dimensions of 2D SGCASs. In this approach, the row dimension is constructed to preserve a flexible arithmetic structure, while the column dimension is extended by incorporating 4-phase Golay numbers, whose lengths \(3, 5, 11, 13\) \cite{Craigen2002} serve as truncation parameters to break the pure power-of-two constraint. It is theoretically established that the proposed truncation preserves the Golay complementary property. 
  Furthermore, the approach supports adjustable sparsity through a tunable parameter, making it applicable to both FCS and PCS.

The rest of this paper is organized as follows. Section II introduces the necessary notations, definitions, and system models. Section III presents our main constructions of 2D SGCASs and provides a comparative analysis with existing works. Simulation results are given in Section IV. Finally, Section V concludes the paper.
\section{Preliminaries And Notations}
The following notations are used throughout this paper. 
\begin{itemize}
	\item \(\mathbb{Z}_q = \{0, 1, \dots, q-1\}\) denotes the ring of integers modulo \(q\).
	\item \(\xi = e^{2\pi\sqrt{-1}/q}\) denotes a primitive \(q\)-th root of unity.
	\item For a complex number $z$, $|z|$ denotes its modulus; for a finite set $S$, $|S|$ denotes its cardinality.
	\item \((\cdot)^*\) and \((\cdot)^\mathrm{T}\) refer to the complex conjugate and transpose, respectively.
	\item \((\bar{\cdot})\) denotes the binary complement, i.e., \(\bar{y}=1-y\).
	\item \(\mathrm{vec}(\cdot)\) stacks a matrix column-wise into a column vector. 
	\item \(\mathbb{C}^{R\times T}\) represents the space of \(R \times T\) complex matrices.  
	\item \((\cdot)\)-th bit stands for the \((\cdot)\)-th bit in the binary representation of an integer.
	\item \(\junit\) denotes the imaginary unit, i.e., \(\junit= \sqrt{-1}\).
\end{itemize}

\emph{Definition 1:}
	Let \(\boldsymbol{A} = [A_{g,i}]\) be an \(L_1 \times L_2\) complex-valued array with \(0 \leq g \leq L_1-1\), \(0 \leq i \leq L_2-1\), and \(|A_{g,i}| \in \{0, 1\}\). The 2D aperiodic autocorrelation function of \(\boldsymbol{A}\) at shift \((u_1, u_2)\) is defined as
	\begin{align}
		&\rho_{\boldsymbol{A}}(u_1, u_2) \notag \\ &=  
	\begin{cases}
		\sum\limits_{g=0}^{L_1-1-u_1} \sum\limits_{i=0}^{L_2-1-u_2} A_{g+u_1, i+u_2}A_{g, i}^{*},  0 \leq u_1 < L_1, \\ \qquad\qquad \qquad\qquad \qquad \qquad\qquad \; 0 \leq u_2 < L_2; \\
		\sum\limits_{g=0}^{L_1-1-u_1} \sum\limits_{i=0}^{L_2-1+u_2} {A_{g+u_1,i} A^{*}_{g,i-u_2}}, 0 \leq u_1 < L_1,\\ \qquad\qquad \qquad\qquad \qquad \qquad \quad \; -L_2 < u_2 < 0;\\
		\sum\limits_{g=0}^{L_1-1+u_1} \sum\limits_{i=0}^{L_2-1+u_2} A_{g, i}A_{g-u_1, i-u_2}^{*}, -L_1 < u_1 < 0,\\ \qquad\qquad \qquad\qquad \qquad \qquad \qquad \; -L_2 < u_2 < 0; \\
		\sum\limits_{g=0}^{L_1-1+u_1} \sum\limits_{i=0}^{L_2-1-u_2} A_{g, i+u_2}A_{g-u_1, i}^{*}, -L_1 < u_1 < 0,\\  \qquad\qquad \qquad\qquad \qquad \qquad \quad \qquad  0 \leq u_2 < L_2.
	\end{cases}
	\end{align}
	
If \(\boldsymbol{A}\) is a array with entries \(A_{g,i} = \xi^{a_{g,i}}\) for \(a_{g,i} \in \mathbb{Z}_q\), then \(\boldsymbol{A}\) is referred to as the complex-valued array associated with the \(q\)-ary array \([a_{g,i}]\).

\emph{Definition 2:} Let \(\mathcal{A}=\{\boldsymbol{A}^0,\boldsymbol{A}^1,\dots,\boldsymbol{A}^{R-1}\}\) be a set of \(R\) arrays of size \(L_1\times L_2\), where each array contains \(K \ge 0\) zero entries. Define the sparsity of the arrays as $S = K/(L_1L_2)$, then the array set \(\mathcal{A}\) is called an \((R, L_1, L_2, S)\)-SGCAS if it satisfies
	\begin{equation}
		\sum_{r=0}^{R-1} \rho_{\boldsymbol{A}^r}(u_1, u_2) = 
		\begin{cases}
			R(L_1L_2-K), & (u_1, u_2) = (0,0); \\
			0, & (u_1, u_2) \neq (0,0).
		\end{cases}
	\end{equation}
	In addition, when \(K= 0\) (i.e., \(S = 0\)), the set \(\mathcal{A}\) reduces to an \((R, L_1, L_2)\)-GCAS. If \(R=2\), a SGCAS is termed a sparse GCAP. 
	
\subsection{Restricted Generalized Boolean Functions}
    A 2D GBF is a mapping \(
	f: \mathbb{Z}_{2}^m \times \mathbb{Z}_{2}^n \rightarrow \mathbb{Z}_q\),
	defined on \(m + n\) variables \(x_1, x_2, \dots, x_m, y_1, y_2, \dots, y_n\), where \(x_{l_1}, y_{l_2} \in {\mathbb{Z}_{2}} (1\leq l_1 \leq m, 1\leq l_2 \leq n)\). Each 2D GBF uniquely determines a \(2^m \times 2^n\) array over \(\mathbb{Z}_q\) as follows:
	\begin{equation}
		\boldsymbol{f} = 
		\begin{bmatrix}
			f_{0,0} & f_{0,1} & \cdots & f_{0,2^n-1} \\
			f_{1,0} & f_{1,1} & \cdots & f_{1,2^n-1} \\
			\vdots & \vdots & \ddots & \vdots \\
			f_{2^m-1,0} & f_{2^m-1,1} & \cdots & f_{2^m-1,2^n-1}
		\end{bmatrix},
	\end{equation}
where  \(f_{g,i} = f((g_1,\dots,g_m), (i_1,\dots,i_n))\),  \((g_1,\dots,g_m)\) and \((i_1,\dots,i_n)\) are the binary expansions of \(g = \sum_{l_1=1}^m g_{l_1} 2^{l_1-1}\) and \(i = \sum_{l_2=1}^n i_{l_2} 2^{l_2-1}\), respectively. Moreover, the complex-valued array associated with \(\boldsymbol{f}\) is defined as \(\xi^{\boldsymbol{f}}=\left[\xi^{f_{g,i}}\right]\).
	
	\emph{Example 1:} Set \( q=4 \), \( m = 2 \), and \( n = 3 \). Consider \(f=x_1y_3+2x_2y_1+3y_2\),  then the complex-valued array corresponding to $f$ is expressed as
	\[\xi^{\boldsymbol{f}}=
	\begin{bmatrix}
		1 & 1 & -\junit & -\junit & 1 & 1 & -\junit & -\junit \\
		1 & 1 & -\junit & -\junit & \junit & \junit & 1 & 1 \\
		1 & -1 & -\junit & \junit & 1 & -1 & -\junit & \junit \\
		1 & -1 & -\junit & \junit & \junit & -\junit & 1 & -1
	\end{bmatrix}.
	\]
	
	For any integer \(\gamma\) with \(0 \leq \gamma \leq m+n\), 
	let \(\bm{z}=(z_1, z_2, \dots, z_\gamma)\) be a vector of \(\gamma\) distinct variables chosen from \(x_1,  x_2, \dots, x_m, y_1, y_2, \dots, y_n\), and let \(\bm{\lambda}=(\lambda_{1}, \lambda_{2}, \dots, \lambda_{\gamma}) \in \mathbb{Z}_{2}^{\gamma}\). The 2D RGBF, denoted by \(f|_{\bm{z}=\bm{\lambda}}\), is obtained by constraining the vector \(\bm{z}\) in \(f\) to the given vector \(\bm{\lambda}\). To simplify, denote by $\boldsymbol{f}|_{\bm{z}=\bm{\lambda}}$ the complex-valued array corresponding to \(f|_{\bm{z}=\bm{\lambda}}\), satisfying
	\begin{equation}
	[\boldsymbol{f}|_{\bm{z}=\bm{\lambda}}]_{g,i}=
	\begin{cases}
		\xi^{f_{g,i}}, & \text{if } z_{\epsilon} =\lambda_{\epsilon} \text{ for } \epsilon = 1, 2, \dots, \gamma; \\
	    0, & \text{otherwise}.
	\end{cases}
	\end{equation}
Clearly, the array \(\boldsymbol{f}|_{\bm{z}=\bm{\lambda}}\) contains \(2^{m+n-\gamma}\) nonzero entries, yielding a sparsity level of \[\frac{2^{m+n}-2^{m+n-\gamma}}{{2^{m+n}}} = \frac{2^\gamma-1}{2^\gamma}.\]
 
\emph{Example 2:} Building upon Example 1, take \( \gamma= 2 \). Let \(\bm{z}=(y_1, x_1)\) and \(\bm{\lambda}=(0, 1)\),  then the associated complex-valued array \(\boldsymbol{f}|_{\bm{z}=\bm{\lambda}}\) can be written as 
\[\boldsymbol{f}|_{\bm{z}=\bm{\lambda}}=
   \begin{bmatrix}
	0 & 0 & 0 & 0 & 0 & 0 & 0 & 0 \\
	1 & 0 & -\junit & 0 & \junit & 0 & 1 & 0 \\
	0 & 0 & 0 & 0 & 0 & 0 & 0 & 0 \\
	1 & 0 & -\junit & 0 & \junit & 0 & 1 & 0
	\end{bmatrix}.
	\]
	
To construct SGCASs with size not restricted to power-of-two in either dimension, we define $\boldsymbol{f}^{(L,L')}|_{\bm{z}=\bm{\lambda}}$ as the truncated array of $\boldsymbol{f}|_{\bm{z}=\bm{\lambda}}$ by discarding its last $L$ rows and last 
$L'$ columns. In what follows, we shall write $\boldsymbol{f}|_{\bm{z}=\bm{\lambda}}$ for $\boldsymbol{f}^{(L,L')}|_{\bm{z}=\bm{\lambda}}$ when the truncation parameters \(L\) and \(L'\)
are known from the context.
	
\subsection{System Model}
Consider a downlink massive MIMO system where a BS equipped with an \(L_1 \times L_2\) URA serves multiple single-antenna users. The array response matrix \(\boldsymbol{V}(\varphi, \theta)\) of the URA at direction \((\varphi, \theta)\) has its \((g,i)\) entries
\begin{equation}
[\boldsymbol{V}(\varphi ,\theta)]_{g, i}=e^{-j\frac {2\pi }{\nu }gd_{y}\sin \varphi \sin \theta -j\frac {2\pi }{\nu }id_{x}\sin \varphi \cos \theta},
\end{equation} 
for \(g=0, 1, \dots, L_1-1\), \(i=0, 1, \dots, L_2-1\), \(\theta \in [0,2\pi]\), and \(\varphi \in [0, \pi / 2]\), where \(\nu\) represents the carrier wavelength, \(d_x\) and \(d_y\) stand for the inter-element spacings along the URA's horizontal and vertical directions, respectively. 

To improve spatial diversity and enhance communication reliability, the orthogonal space-time block code (STBC) is employed for data transmission, and an \(R \times T\) orthogonal STBC is defined as
\begin{equation}
\boldsymbol{S} \triangleq
\begin{bmatrix}
	s_0(0) & s_0(1) & \cdots & s_0(T-1) \\
	s_1(0) & s_1(1) & \cdots & s_1(T-1) \\
	\vdots & \vdots & \ddots & \vdots \\
	s_{R-1}(0) & s_{R-1}(1) & \cdots & s_{R-1}(T-1)
\end{bmatrix} \in \mathbb{C}^{R\times T}.
\end{equation}

Following this, consider the precoding matrices \(\boldsymbol{A}^r\) with size \(L_1 \times L_2\) for \(r=0, 1, \dots, R-1\), the encoded symbols are expressed as 
\begin{align}
	\bm{x}(t) &=\left(x_0(t), x_1(t), \dots, x_{L_1L_2-1}(t)\right)^{\mathrm{T}} \notag \\
	& = \mathrm{vec} \left(\sum_{r=0}^{R-1} \boldsymbol{A}^r \cdot s_r(t)\right), \ t=0, 1, \dots, T-1,
\end{align}
which are transmitted over the \(L_1 L_2\) antennas of the URA. 
Under a line-of-sight (LOS) channel with no multipath, the signal received by a user at the direction  \((\varphi, \theta)\) is 
\begin{align}
	y(t)=\sum_{r=0}^{R-1}\big[\mathrm{vec}(\boldsymbol{V}(\varphi, \theta))^{\mathrm{T}} \mathrm{vec}(\boldsymbol{A}^r)\big] \cdot s_r(t)+\eta(t) 
\end{align}
for \(t=0, 1, \dots, T-1\), where \(\eta(t)\) denotes the additive white Gaussian noise at time \(t\).

\subsection{2D Arrays for Omnidirectional Precoding}
To achieve omnidirectional transmission, the precoding matrices must satisfy the following two requirements. 

 \emph{Requirement 1 \cite{Li2021}:} 
 The received power 
  \begin{equation}
  	E=\sum_{r=0}^{R-1} \left\lvert [\mathrm{vec}(\boldsymbol{V}(\varphi, \theta))^{\mathrm{T}} \mathrm{vec}\left(\boldsymbol{A}^r\right)] \right\rvert^2
  \end{equation}
  must be constant for all directions \((\varphi,\theta)\).
  
  \emph{Requirement 2 \cite{Su2019}:} The per-antenna average transmit power must be equal, i.e., for \( \forall\  0 \leq g \leq L_1-1\) and \(0 \leq i \leq L_2-1\),
  
  \begin{equation}
  \sum_{r=0}^{R-1} |A_{g,i}^r|^2 = \text{const}.
\end{equation}
  
 Next, we recall two lemmas on the precoding matrices that guarantee the above two requirements under FCS and PCS, respectively.
 
   \emph{Lemma 1 \cite{Li2021}:} For an \(L_1 \times L_2\) URA, if the array set \(\{\boldsymbol{A}^0, \boldsymbol{A}^1, \dots, \boldsymbol{A}^{R-1}\}\) forms a unimodular \((R, L_1, L_2)\)-GCAS, then the requirement 1 and 2 are satisfied. Thus, it can serve as precoding matrices for FCS.
   
   \emph{Lemma 2 \cite{Pai2026}:} If a set \(\mathcal{A}\) is a \((R, L_1, L_2, S)\)-SGCAS where \(S\) denotes the sparsity of the arrays in the set, then the requirement 1 under PCS is fulfilled. Suppose that $\{I_1, I_2, \dots, I_{U-1}\}$ forms a uniform partition of $\{0, 1, \dots, L_1L_2 - 1\}$, where $U \mid R$. For $r = 0,1,\dots,R-1$, $g = 0,1,\dots,L_1-1$, and $i = 0,1,\dots,L_2-1$, we set 
  \[
  |A^r_{g,i}| =
  \begin{cases}
  	1, & \text{if } (g + iL_1) \in I_{(r \bmod U)}, \\
  	0, & \text{otherwise}.
  \end{cases}
  \]
   Then the requirement 2 for PCS is satisfied. Hence, the SGCAS \(\mathcal{A}\) with  \(S=(U-1)/U\) can be adopted for OP under PCS.
  
   
\section{Constructions of 2D SGCASs}
This section presents four direct constructions of 2D SGCASs with non-power-of-two sizes in both dimensions. The proposed constructions are applicable as precoding matrices for both FCS and PCS.

The following parameters and conventions are common to all four constructions.

\emph{Basic integer parameters:} Let \(q\), $m$, \(n\), \(n_1\), \(k\), \(v\), and \(\gamma\) be nonnegative integers satisfying
\(
2 \mid q,\ 1 \le k<m,\ n_1 < n,\ 0 \le v \le m-k,\ 0 \le \gamma \le k+1\) and \( \gamma \le n_1+v\).

\emph{Restriction variables:} For \(\lambda \in \{0,1,\dots,2^{k+1}-1\}\), let \(\bm{\lambda} = (\lambda_1,\lambda_2,\dots,\lambda_{k+1})\) be its binary expansion, and let \(\bm{\lambda}_\gamma=(\lambda_1,\lambda_2,\dots,\lambda_{\gamma})\) denote its length-\(\gamma\) prefix.
Let $P_1 \subseteq \{1,2,\dots,v\}$ and $P_2 \subseteq \{1,2,\dots,n_1\}$ be the index sets of the restricted \(x\)- and \(y\)-variables, respectively, with \(|P_1|+|P_2|=\gamma\). Then the vector $\bm{z}$ consists of all $x_{l_1}$ with $l_1\in P_1$ and all $y_{l_2}$ with $l_2\in P_2$, with these entries arranged in arbitrary order.
The restriction \(\bm{z} = \bm{\lambda}_\gamma\) is applied in all constructions. 

\emph{Permutations:} Let \(\pi\) be a permutation of \(\{1,2,\dots,m\} \setminus P_1 \) and \(\sigma\) be a permutation of \(\{1,2,\dots,n_1\}\setminus P_2\). For notational convenience, we write \(m_1=m-|P_1| > k\) and \(n_2=n_1-|P_2| \ge 0\). In addition, the permutation \(\pi\) is subject to the following three conditions:
\begin{itemize}
	\item \(\{\pi(1), \pi(2), \dots, \pi(v-|P_1|)\}=\{1, 2, \dots, v\} \setminus P_1\).
	\item \(\pi(m_1-k+1) < \pi(m_1-k+2) < \dots < \pi(m_1-1) < \pi(m_1)=m\).
	\item For any integer \(\alpha\) with \(1 \le \alpha \le k-1\) and any \(2 \le s \le m_1-k\), if \(\pi(s)<\pi(m_1-k+\alpha)\), then \(\pi(s-1) < \pi(m_1-k+\alpha)\).
\end{itemize}

\emph{Base RGBF:} A 2D RGBF over \(\mathbb{Z}_q\) is defined as
\begin{align}
	f_1 |_{\bm{z}=\bm{\lambda}_\gamma}  &= \frac{q}{2} \left(\sum_{s=1}^{m_1-k-1} x_{\pi(s)} x_{\pi(s+1)}+ \sum_{t=1}^{n_2-1} y_{\sigma(t)} y_{\sigma(t+1)}\right) \notag \\  &\quad +\sum_{l_1=1, l_1 \notin P_1}^{m}c_{l_1}x_{l_1} +\sum_{l_2=1, l_2 \notin P_2}^{n_1}c'_{l_2}y_{l_2} +c_0, 
\end{align}
where \(c_{l_1}, c'_{l_2}, c_0 \in \mathbb{Z}_q \).

\emph{Construction 1:}(Column Length \(3 \cdot 2^{n-2}\))

	Let \( n \geq 2 \) and \(n_1=n-2\).
	
	Case \(n_2 > 0\): Define a 2D RGBF over \(\mathbb{Z}_q\) as
	\begin{align}
		f|_{\bm{z}=\bm{\lambda}_\gamma} &= \Big(f_1-\frac{q}{4}y_{\sigma(n_2)}(2x_{m}y_{n-1}+2y_n-y_{n-1}\bar{y}_n) \notag \\ & \quad + \frac{q}{2}\bar{x}_my_n-\frac{q}{4}x_{m}y_{n-1}\Big) \Big |_{\bm{z}=\bm{\lambda}_\gamma}.
	\end{align}
For \(\lambda \in \{0, 1, \dots, 2^{k+1}-1\}\), the array \(\boldsymbol{A}^\lambda\)   is constructed as
\begin{align}
	\boldsymbol{A}^\lambda=\Bigg(& \boldsymbol{f} + \frac{q}{2} \sum_{\alpha=1}^{k-1} \lambda_\alpha x_{\pi(m_1-k+\alpha)} 
	+ \frac{q}{2} \lambda_k x_{\pi(1)} \notag \\ \quad &+ \frac{q}{2} \lambda_{k+1} y_{\sigma(1)} \Bigg)
	\bigg|_{\bm{z}=\bm{\lambda}_\gamma}.
\end{align}

	Case \(n_2 = 0\): The permutation \(\sigma\) does not exist, and the vector \(\bm{z}\) reduces to \(\left((x_{l_1})_{l_1\in P_1}\right)\). The array \(\mathbf{A}^\lambda\) is obtained by replacing \(y_{\sigma(n_2)}\) with \(\lambda_{k+1} \in \{0,1\} \) in \(	f|_{\bm{z}=\bm{\lambda}_\gamma}\). That is,
		\begin{align*}
		\boldsymbol{A}^\lambda
		& = \Bigg( \boldsymbol{f_1}+\frac{q}{2}\bar{x}_my_n -\frac{q}{4}x_{m}y_{n-1}+ \frac{q}{2} \sum_{\alpha=1}^{k-1} \lambda_\alpha x_{\pi(m_1-k+\alpha)} \notag \\& \;\;
		+ \frac{q}{2} \lambda_k x_{\pi(1)}-\frac{q}{4}\lambda_{k+1}(2x_{m}y_{n-1}+2y_n-y_{n-1}\bar{y}_n)\Bigg)
		\bigg|_{\bm{z}=\bm{\lambda}_\gamma}.
	\end{align*}

\emph{Theorem 1:}
	The array set \(\mathcal{A} =\big\{\boldsymbol{A}^0, \boldsymbol{A}^1, \dots, \boldsymbol{A}^{2^{k+1}-1} \big\}\) generated by Construction 1 forms a \[ \big( 2^{k+1}, 2^{m-1} + \sum_{\alpha=1}^{k-1} d_\alpha 2^{\pi(m_1-k+\alpha)-1} + d_0 2^v, 3 \cdot 2^{n-2}, S \big)\]-SGCAS, where \(d_\alpha, d_0 \in \{0,1\}\) and \(S = (2^\gamma-1) / {2^\gamma}\).
	\begin{IEEEproof} 
		The proof is presented for the case \(n_2 > 0\), \(L_1 = 2^{m-1} + \sum_{\alpha=1}^{k-1} 2^{\pi(m_1-k+\alpha)-1} + 2^v\), \(L_2 = 3\cdot 2^{n-2}\), and \(\gamma = k+1\). The other cases follow by analogous arguments.
		
	For \(0 \leq u_1 < L_1\), \(0 \leq u_2 < L_2\), and \((u_1, u_2) \neq (0,0)\), it suffices to show
		\begin{equation}
		\sum_{\lambda=0}^{2^{k+1}-1} \sum\limits_{g=0}^{L_1-1-u_1} \sum\limits_{i=0}^{L_2-1-u_2} A^{\lambda}_{g+u_1, i+u_2} \big(A^{\lambda}_{g, i}\big)^* = 0.
		\end{equation}
		
	    Let \(h=g+u_1\) and \(j=i+u_2\), where \((h_1, h_2, \dots, h_m)\) and \((g_1, g_2, \dots, g_m)\) are the binary representations of \(h\) and \(g\), and \((j_1, j_2, \dots, j_n)\) and \((i_1, i_2, \dots, i_n)\) are those of \(j\) and \(i\), respectively. The term \(\mathbf{A}^\lambda_{h,j}(\mathbf{A}^\lambda_{g,i})^*\) is nonzero only if
	    \begin{align}
	    h_{l_1} = g_{l_1} = \lambda_{\alpha}, \quad \text {for} \; l_1 \in P_1, \notag \\ 
	     j_{l_2}= i_{l_2} = \lambda_{\alpha'}, \quad \text {for} \; l_2 \in P_2,
	   \end{align}
	    where \(\alpha \neq \alpha' \in \{1,2,\dots,\gamma\}\).
	    
	    The proof proceeds by partitioning the possible shifts \((u_1,u_2)\) into seven cases. In each case, the nonzero terms are shown to cancel in pairs.
	    		
		\emph{Case 1:} \(u_1 \geq 0\), \(u_2>0\), and \(j_{\sigma(1)} \neq i_{\sigma(1)}\).
		
		Let \(\lambda'\) be the integer obtained from \(\lambda\) by flipping its \((k+1)\)-th bit, i.e., \(\lambda'_{k+1} = 1 - \lambda_{k+1}\). If \(\lambda_{k+1}=h_{l_1} = g_{l_1}  \) for some \(l_1 \in P_1\), let \(g'\) differ from \(g\) only at the \(l_1\)-th bit, i.e., \(g'=g+(\lambda'_{k+1}-\lambda_{k+1})2^{l_1-1}\). Then, we obtain  
		\[
			a^{\lambda'}_{g', i}-a^{\lambda}_{g, i} \equiv \frac{q}{2}i_{\sigma(1)} \pmod{q}.\] 
			
		Similarly, we have 
		\(a^{\lambda'}_{h', j}-a^{\lambda}_{h, j} \equiv \frac{q}{2} j_{\sigma(1)} \pmod{q}\). 
		Thus, 
		\[a^{\lambda}_{h, j}-a^{\lambda}_{g, i} + a^{\lambda'}_{g', i}-a^{\lambda'}_{h', j} \equiv \frac{q}{2} \big(i_{\sigma(1)}-j_{\sigma(1)} \big) \equiv \frac{q}{2} \pmod{q},\]
		which implies \(\xi^{a^{\lambda}_{h, j}-a^{\lambda}_{g, i}} + \xi^{a^{\lambda'}_{h', j}-a^{\lambda'}_{g', i}} = 0\). 
		
		If \(\lambda_{k+1}=j_{l_2}= i_{l_2}\) for some \(l_2 \in P_2\), by a similar argument, we obtain \(\xi^{a^{\lambda}_{h, j}-a^{\lambda}_{g, i}} + \xi^{a^{\lambda'}_{h, j'}-a^{\lambda'}_{g, i'}} = 0\).
		
		\emph{Case 2:} \(u_1 \geq 0\), \(u_2>0\), \( j_{\sigma(1)} = i_{\sigma(1)}\), and there exists \(t \in \{1, 2, \dots, n_2\}\) such that \( j_{\sigma(t)} \neq i_{\sigma(t)}\). 
		
		Suppose 
		\[\hat{t} = \min \left\{t \in \{1, 2, \dots, n_2\} \mid j_{\sigma(t)} \neq i_{\sigma(t)} \right\}.\]
		Let \(j'\) and \(i'\) be integers that differ from \(j\) and \(i\) merely at the \(\sigma(\hat{t}-1)\)-th bit, satisfying \(j'_{\sigma(\hat{t}-1)}=1-j_{\sigma(\hat{t}-1)}\) and \(i'_{\sigma(\hat{t}-1)}=1-i_{\sigma(\hat{t}-1)}\). Then, 
		\begin{align}
			& a^{\lambda}_{g, i'}-a^{\lambda}_{g, i} \notag \\ & = \frac{q}{2} \left(i_{\sigma(\hat{t}-2)}i'_{\sigma(\hat{t}-1)}-i_{\sigma(\hat{t}-2)}i_{\sigma(\hat{t}-1)} +i'_{\sigma(\hat{t}-1)}i_{\sigma(\hat{t})} \right. \notag \\ & \quad \left. - i_{\sigma(\hat{t}-1)}i_{\sigma(\hat{t})}\right) + c'_{\sigma(\hat{t}-1)} \left(i'_{\sigma(\hat{t}-1)}-i_{\sigma(\hat{t}-1)}\right) \notag\\ & \equiv \frac{q}{2} \left(i_{\sigma(\hat{t}-2)} + i_{\sigma(\hat{t})}\right) + c'_{\sigma(\hat{t}-1)} \left(1-2i_{\sigma(\hat{t}-1)}\right) \pmod{q}.
		\end{align}
		
		Similarly,
		\begin{align}
			& a^{\lambda}_{h, j'}-a^{\lambda}_{h, j} \notag \\ & \equiv \frac{q}{2} \left(j_{\sigma(\hat{t}-2)} + j_{\sigma(\hat{t})}\right) + c'_{\sigma(\hat{t}-1)} \left(1-2j_{\sigma(\hat{t}-1)}\right) \pmod{q}. 
		\end{align}
		Thus, \[a^{\lambda}_{h, j}-a^{\lambda}_{g, i} + a^{\lambda}_{g, i'}-a^{\lambda}_{h, j'} \equiv \frac{q}{2} \big(i_{\sigma(\hat{t})}-j_{\sigma(\hat{t})} \big) \equiv \frac{q}{2} \pmod{q},\] which implies \(\xi^{a^{\lambda}_{h, j}-a^{\lambda}_{g, i}} + \xi^{a^{\lambda}_{h, j'}-a^{\lambda}_{g, i'}} = 0\).
		
		\emph{Case 3:} \(u_1 \geq 0\), \(u_2>0\), and \( j_{\sigma(t)} = i_{\sigma(t)}\) for \(t \in \{1, 2, \dots, n_2\}\).
		
		Since \(0 < u_2 \leq L_2-1=3 \cdot 2^{n-2}-1\), it follows that \(u_2=2^{n-2}\) or \(u_2=2^{n-1}\). By the definition of $f|_{\bm{z}=\bm{\lambda}_\gamma}$, 
		it can be rewritten in matrix form:
		\begin{equation}
	    \begin{pmatrix}
			f_1 & f_1+\frac{q}{4}y_{\sigma(n_2)} & f_1-\frac{q}{2}y_{\sigma(n_2)}+\frac{q}{2}\\
		f_1 & f_1-\frac{q}{4}y_{\sigma(n_2)}-\frac{q}{4} & f_1-\frac{q}{2}y_{\sigma(n_2)}
		\end{pmatrix}.
		\end{equation}
		
		Let 
		\begin{align*}
		\Delta=&\frac{q}{2} \sum_{s=1}^{m_1-k-1} \big(h_{\pi(s)}h_{\pi(s+1)}-g_{\pi(s)}g_{\pi(s+1)}\big)\notag \\ &+\sum_{l_1=1, l_1 \notin P_1}^{m} c_{l_1}\left(h_{l_1}-g_{l_1}\right).
		\end{align*}
		
		If \(u_2=2^{n-2}\), then:
		
		when \(h_m=g_m\), 
		\begin{align}
			\sum_{i=0}^{2^{n-1}-1} \xi^{a^{\lambda}_{h, j}-a^{\lambda}_{g, i}} \notag \\  =\xi^{\Delta} \sum_{i_{\sigma(n_2)}=0}^{1} &\left(\xi^{\frac{q}{4}i_{\sigma(n_2)}}+\xi^{-\frac{3q}{4}i_{\sigma(n_2)}+\frac{q}{2}}+\xi^{-\frac{q}{4}i_{\sigma(n_2)}-\frac{q}{4}} \notag \right. \\
			&\quad \left. +\xi^{-\frac{q}{4}i_{\sigma(n_2)}+\frac{q}{4}}\right) =0.
		\end{align}

		when \(h_m \neq g_m\), 
		\begin{align}
				& \sum_{i=0}^{2^{n-1}-1} \xi^{a^{\lambda}_{h, j}-a^{\lambda}_{g, i}} \notag \\
		& =\xi^{\Delta} \sum_{i_{\sigma(n_2)}=0}^{1} \left(\xi^{-\frac{q}{4}i_{\sigma(n_2)}-\frac{q}{4}}+\xi^{-\frac{3q}{4}i_{\sigma(n_2)}}\right) =0.
		\end{align}
		
		If \(u_2=2^{n-1}\), then:
		
		when \(h_m=g_m\), 
		\begin{align}
			&\sum_{i=0}^{2^{n-2}-1} \xi^{a^{\lambda}_{h, j}-a^{\lambda}_{g, i}}  \notag \\ & \quad =\xi^{\Delta} \sum_{i_{\sigma(n_2)}=0}^{1} \left(\xi^{-\frac{q}{2}i_{\sigma(n_2)}+\frac{q}{2}}+\xi^{-\frac{q}{2}i_{\sigma(n_2)}}\right) =0.
		\end{align}
		
When \(h_m \neq g_m\), 
		\begin{align}
			\sum_{i=0}^{2^{n-2}-1} \xi^{a^{\lambda}_{h, j}-a^{\lambda}_{g, i}} =\xi^{\Delta} \sum_{i_{\sigma(n_2)}=0}^{1} \xi^{-\frac{q}{2}i_{\sigma(n_2)}} =0.
		\end{align}
		
		\emph{Case 4:} \( u_1 > 0 \), \( u_2 = 0 \), there exists \(\alpha \in \{1,2, \dots, k-1\}\) such that \(h_{\pi(m_1-k+\alpha)} \neq g_{\pi(m_1-k+\alpha)}\), or \( h_{\pi(1)} \neq g_{\pi(1)}\). 
		
		Let \(\lambda'\) be obtained from \(\lambda\) by flipping its \(\alpha\)-th bit for \(\alpha \in \{1,2, \dots k\}\). An argument analogous to Case 1 yields  \(\xi^{a^{\lambda}_{h, i}-a^{\lambda}_{g, i}} + \xi^{a^{\lambda'}_{h', i}-a^{\lambda'}_{g', i}} = 0\) or \(\xi^{a^{\lambda}_{h, i}-a^{\lambda}_{g, i}} + \xi^{a^{\lambda'}_{h, i'}-a^{\lambda'}_{g, i'}} = 0\).
		
		\emph{Case 5:} \( u_1 > 0 \), \( u_2 = 0 \), and \( h_m \neq g_m\).
		
		In this case, 
		\[a^{\lambda}_{h, i}-a^{\lambda}_{g, i}= -\frac{q}{4} (h_m-g_m) \left(\left(2i_{\sigma(n_2)}+1\right)i_{n-1}+2i_n\right)+\Delta.\]
		
		Since \(i \leq L_2-1=3 \cdot 2^{n-2}-1\), \(i_{n-1}\) and \(i_{n}\) cannot both be 1. Therefore, 
		\begin{align}
			&\sum_{i=0}^{L_2-1} \xi^{a^{\lambda}_{h, i}-a^{\lambda}_{g, i}} =\xi^{\Delta} \sum_{i_{\sigma(n_2)}=0}^{1}\left(\xi^0+\xi^{-\frac{q}{2}i_{\sigma(n_2)}-\frac{q}{4}}+\xi^{-\frac{q}{2}}\right)=0. 
		\end{align}
		
		\emph{Case 6:} \( u_1 > 0 \), \( u_2 = 0 \), \( h_{\pi(1)} = g_{\pi(1)}\), and there exists \(\alpha \in \{1, 2, \dots, k\}\) such that \( h_{\pi(m_1-k+\alpha)} = g_{\pi(m_1-k+\alpha)}=0\). 
		
		Suppose \[\alpha'= \max \{\alpha \in \{1,\dots, k\} \mid h_{\pi(m_1-k+\alpha)} = g_{\pi(m_1-k+\alpha)}=0 \}.\] 
		From the definition of \(\pi\), we have \(v<\pi(m_1-k+1)< \dots <\pi(m_1-k+\alpha')\). Hence 
		\begin{align}
			h,g &<L_1 =\sum_{\alpha=1}^{k}2^{\pi(m_1-k+\alpha)-1}+2^v \notag \\
			&\leq \sum_{\alpha=\alpha'+1}^{k}2^{\pi(m_1-k+\alpha)-1}+2^{\pi(m_1-k+\alpha')}-1,
		\end{align}
		which implies \(h_l=g_l=0\) for all \(l=\pi(m_1-k+\alpha')+1, \dots, m\) with \(l \neq \pi(m_1-k+\alpha'+1), \dots, \pi(m_1)\). 
		
		Let \(\hat{s}= \min \{s \in \{1, 2, \dots, m_1-k\} \mid h_{\pi(s)} \neq g_{\pi(s)}\}\), then \(\pi(\hat{s})<\pi(m_1-k+\alpha')\), and consequently \(\pi(\hat{s}-1)<\pi(m_1-k+\alpha')\). Let \(h'\) and \(g'\) be integers obtained by inverting only the \(\pi(\hat{s}-1)\)-th bit of \(h\) and \(g\), respectively. Then
		\[
			h',g' \leq  \sum_{\alpha=\alpha'+1}^{k}2^{\pi(m_1-k+\alpha)-1}+2^{\pi(m_1-k+\alpha')-1}-1 <L_1.
		\] 
		A computation analogous to Case 2 gives \[\xi^{a^{\lambda}_{h, i}-a^{\lambda}_{g, i}} + \xi^{a^{\lambda}_{h', i}-a^{\lambda}_{g', i}} = 0.\]
		
		\emph{Case 7:} \( u_1 > 0 \), \( u_2 = 0 \), \( h_{\pi(1)} = g_{\pi(1)}\), and \( h_{\pi(m_1-k+\alpha)} = g_{\pi(m_1-k+\alpha)}=1\) for all \(\alpha \in \{1, 2, \dots, k\}\). 
		
		Since \[h,g \leq L_1-1=  \sum_{\alpha=1}^{k}2^{\pi(m_1-k+\alpha)-1}+2^v-1,\] we have \(h_l=g_l=0\) for \(l=v+1, \dots, m-1\) with \(l \neq \pi(m_1-k+1), \dots, \pi(m_1-1)\). 
		
		Let \(\hat{s}= \min \{s \in \{1, 2, \dots, m_1-k\} \mid h_{\pi(s)} \neq g_{\pi(s)}\}\), then \(\pi(\hat{s}) \leq v\). Since \(\{\pi(1), \pi(2), \dots, \pi(v-|P_1|)\}=\{1, 2, \dots, v\} \setminus P_1\), we derive \(\pi(\hat{s}-1) \leq v\). Applying the same pairing argument as in Case 2 yields \[\xi^{a^{\lambda}_{h, i}-a^{\lambda}_{g, i}} + \xi^{a^{\lambda}_{h', i}-a^{\lambda}_{g', i}} = 0.\]
		
From the seven cases above, we obtain that $\sum_{\lambda=0}^{2^{k+1}-1} \rho_{\boldsymbol{A}^\lambda}(u_1, u_2)=0$ when 
$0 \leq u_1 < L_1$, $0 \leq u_2 < L_2$, and $(u_1, u_2) \neq (0,0)$. 
By a similar argument, the same conclusion holds for $0 \leq u_1 < L_1$ 
and $-L_2 < u_2 < 0$. Furthermore, since $\rho_{\boldsymbol{A}^\lambda}(u_1, u_2) = \rho^*_{\boldsymbol{A}^\lambda}(-u_1, -u_2)$, it follows that 
\[\sum_{\lambda=0}^{2^{k+1}-1} \rho_{\boldsymbol{A}^\lambda}(u_1, u_2)=0\] for all $|u_1| < L_1$ and $|u_2| < L_2$ with $(u_1, u_2) \neq (0,0)$.
	
	By the \textit{restricted variables} defined above, the index set $\{0,1,\dots,L_1L_2-1\}$ is uniformly 
	partitioned into $U=2^\gamma$ disjoint subsets. Then, combining the definition of RGBF and \textit{Lemma~2}, we obtain
	\(
	S = (2^\gamma-1) / {2^\gamma}
	\) and the requirements 1 and 2 are fulfilled.
		This completes the proof.  
	\end{IEEEproof}


\emph{Example 3:} Take \( q = 2 \), \( m = 5 \), \( n = 4 \), \( k= 2 \), \( v = 0 \) and \( \gamma= 1 \). Set \(P_2=\{2\}\), then \(\bm{z}=(y_2)\). Let \( \pi = \{1, 2, 3, 4, 5\} \), and \( \sigma=\{1\}\). According to construction 1, consider \( f|_{\bm{z}=\bm{\lambda}_1} = x_1x_2 + x_2x_3 -\frac{1}{2}y_1(2x_5y_3+2y_4-y_3\bar{y}_4)+\bar{x}_5y_4-\frac{1}{2}x_5y_3\). Then we can construct \(\boldsymbol{A}^\lambda=(\boldsymbol{f} + \lambda_1x_4 + \lambda_2x_1+ \lambda_3y_1) |_{\bm{z}=\bm{\lambda}_1}\). Setting \(d_1=d_0=1\), the array set \( \mathcal{A} = \{\boldsymbol{A}^0, \boldsymbol{A}^1, \dots, \boldsymbol{A}^7\} \) forms a \( (8, 25, 12, 1/2) \)-SGCAS. Fig.~2. shows that the sum of aperiodic 
autocorrelations of all arrays in $\mathcal{A}$ vanishes for all nonzero shifts. 

\begin{figure} [!t]
	\centering
	\includegraphics[width=2.5in]{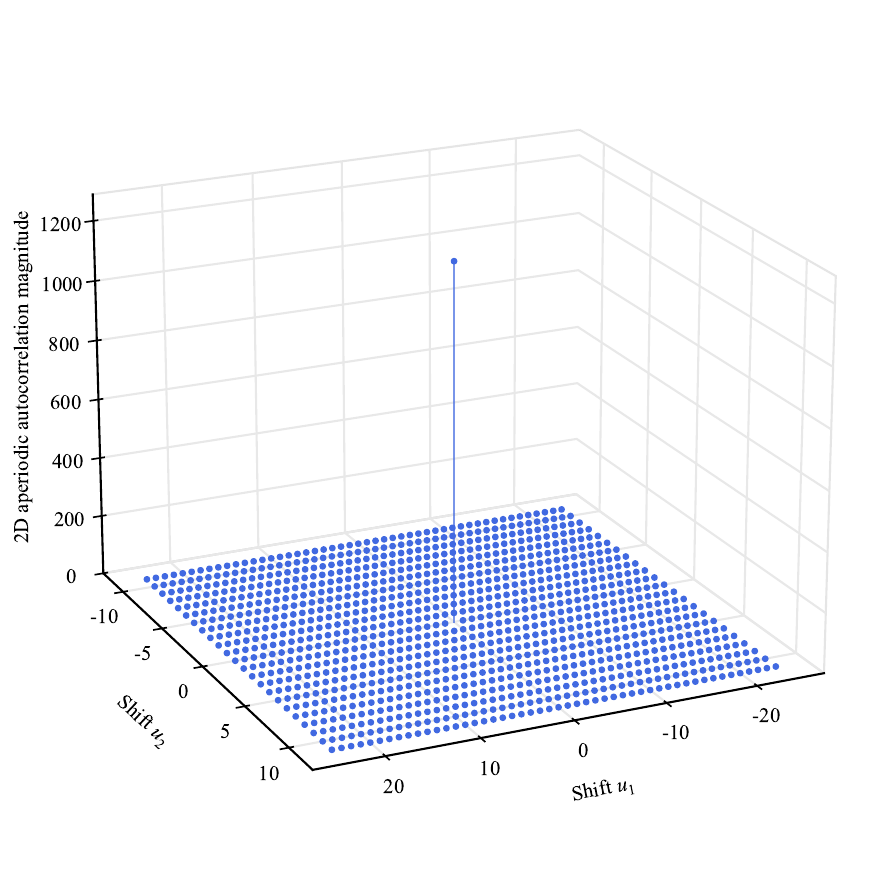} 
	\caption{The sum of the 2D aperiodic autocorrelations of all arrays in $\mathcal{A}$ in Example 3.}
	\label{fig:AACF1}
\end{figure} 

\begin{figure} [!t]
	\centering
	\includegraphics[width=2.5in]{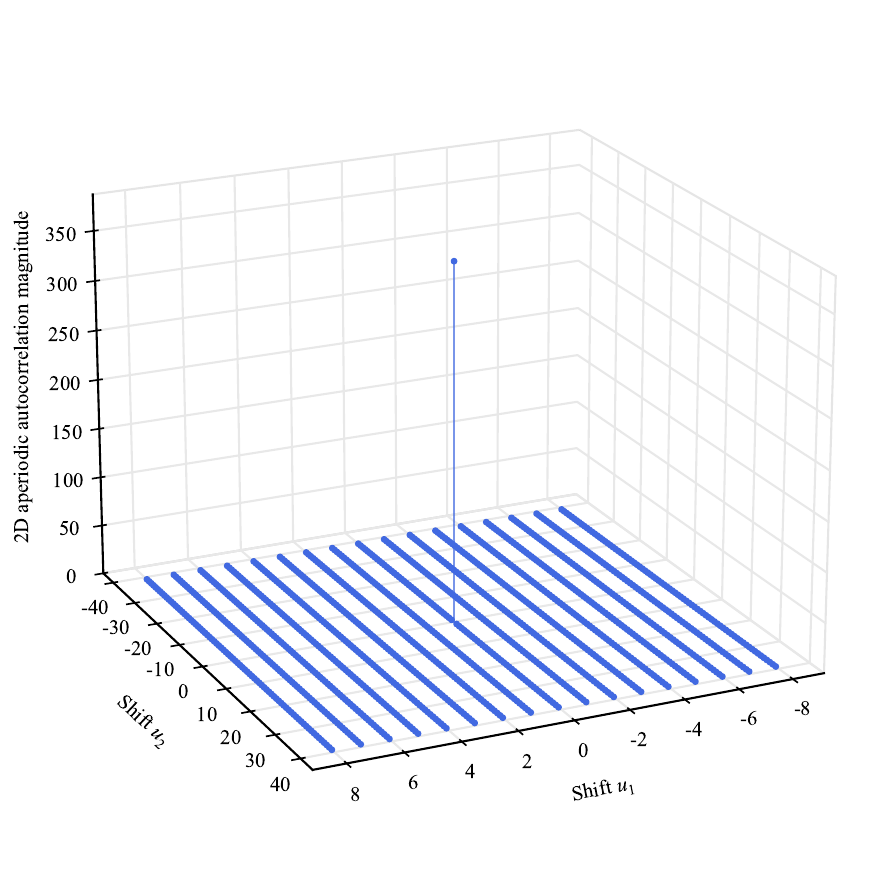} 
	\caption{The sum of the 2D aperiodic autocorrelations of all arrays in Example 4.}
	\label{fig:AACF2}
\end{figure}

\emph{Construction 2:}(Column Length \(5 \cdot 2^{n-3}\))

	Let \( n \geq 3 \) and \( n_1=n-3 \).
	
	When \( n_2 > 0 \), define a 2D RGBF over \(\mathbb{Z}_q\) as
\begin{align}
	&f|_{\bm{z}=\bm{\lambda}_\gamma} \notag \\ & = \Big(f_1+\frac{q}{4}y_{\sigma(n_2)} \big(2y_n - y_{n-2}+2x_m(y_{n-1}\bar{y}_{n-2}-{y}_{n-2})\big) \notag \\ & \quad \quad +\frac{q}{4}(\bar{y}_{n-1}\bar{y}_{n}+2y_{n-2}y_{n-1}+x_m(\bar{y}_{n-1}\bar{y}_{n-2}+2y_{n-2})) \notag \\ & \quad \quad +\frac{q}{2}x_my_n\Big) \Big|_{\bm{z}=\bm{\lambda}_\gamma}.
\end{align}
Then define the array \(\boldsymbol{A}^\lambda\) for \(\lambda \in \{0, 1, \dots, 2^{k+1}-1\}\) as
\begin{align}
	\boldsymbol{A}^\lambda=\Bigg( & \boldsymbol{f} + \frac{q}{2} \sum_{\alpha=1}^{k-1} \lambda_\alpha x_{\pi(m_1-k+\alpha)} 
	+ \frac{q}{2} \lambda_k x_{\pi(1)} \notag \\
	\quad &+ \frac{q}{2} \lambda_{k+1} y_{\sigma(1)} \Bigg)
	\bigg|_{\bm{z}=\bm{\lambda}_\gamma}.
\end{align}

When \(n_2 = 0 \), the array \(\boldsymbol{A}^\lambda\) is defined by substituting \(\lambda_{k+1} \) for \(y_{\sigma(n_2)}\) in \(f|_{\bm{z}=\bm{\lambda}_\gamma}\).   


\emph{Theorem 2:}
The array set \(\mathcal{A} = \big\{\boldsymbol{A}^0, \boldsymbol{A}^1, \dots, \boldsymbol{A}^{2^{k+1}-1} \big\}\)  generated by Construction 2 forms a \[\big( 2^{k+1}, 2^{m-1} + \sum_{\alpha=1}^{k-1} d_\alpha 2^{\pi(m_1-k+\alpha)-1} + d_0 2^v, 5 \cdot 2^{n-3}, S \big)\]-SGCAS, where \(d_\alpha, d_0 \in \{0,1\}\) and \(S = (2^\gamma-1) / {2^\gamma}\).
\begin{IEEEproof}
	 The proof follows by an argument analogous to that of Theorem 1 , with the only difference 
	 occurring in Case 3. The critical shifts in this case are \(u_2 = 2^{n-3}, 2^{n-2}, 3 \cdot 2^{n-3}\) and \(2^{n-1}\), and the corresponding summations evaluate to zero by a similar method. 

\end{IEEEproof}

\emph{Example 4:} Let \( q = 2 \), \( m = 4 \), \( n = 6 \), \( k = 1\), \( v = 0 \) and \( \gamma= 2 \). Set \(P_2=\{1,3\}\),then \(\bm{z}=(y_1,y_3)\). Let \( \pi = \{1, 3, 2, 4\} \), and \( \sigma=\{2\} \). Following construction 2, consider \( f|_{\bm{z}=\bm{\lambda}_2} = x_1x_3+x_3x_2+ \frac{1}{2}y_2(2y_6-y_4+2x_4(\bar{y}_4y_5-y_4))+y_4y_5+\frac{1}{2}\bar{y}_5\bar{y}_6+\frac{1}{2}x_4(\bar{y}_4\bar{y}_5+2y_4+2y_6)\). Then \( \boldsymbol{A}^\lambda = (\boldsymbol{f} + \lambda_1x_1+ \lambda_2y_2) |_{\bm{z}=\bm{\lambda}_2}\), and the array set \( \mathcal{A} = \{\boldsymbol{A}^0, \boldsymbol{A}^1, \boldsymbol{A}^2, \boldsymbol{A}^3\} \) with \(d_0=1\) is a \( (4, 9, 40, 3/4) \)-SGCAS. The sum of aperiodic autocorrelations is shown in Fig.~3.

\emph{Construction 3:} (Column Length \(11 \cdot 2^{n-4}\))

	Let \( n \geq 4 \) and \(n_1=n-4\).
	
		When  \( n_2 > 0 \), define a 2D RGBF as
\begin{align}
	&f|_{\bm{z}=\bm{\lambda}_\gamma} \notag \\ & \quad =\Big(f_1+ \frac{q}{4}y_{\sigma(n_2)}\bar{y}_{n-3}\bar{y}_{n-1}(\bar{y}_{n-2}-y_n)(2x_m-1)\notag \\ & \quad +  \frac{q}{2}y_{\sigma(n_2)}({y}_{n-3}+x_m)-\frac{q}{4}y_{n-2}y_{n-1}(1+{y}_{n-3}) \notag \\ & \quad +\frac{q}{4}\bar{y}_{n-2}\left(y_{n-3}\bar{y}_{n}+y_{n}\right)+ \frac{q}{2}\bar{y}_{n-3}\left(y_{n-2}\bar{y}_{n}+y_{n-1}\right) \notag \\ & \quad +\frac{q}{4}x_m\bar{y}_{n-3}(2\bar{y}_{n-2}y_n  +2y_{n-2}\bar{y}_{n-1}-1)\Big) \Big|_{\bm{z}=\bm{\lambda}_\gamma}.
\end{align}
Then we define \(\boldsymbol{A}^\lambda\) as
\begin{align}
\boldsymbol{A}^\lambda =
	&\Bigg( \boldsymbol{f} + \frac{q}{2} \sum_{\alpha=1}^{k-1} \lambda_\alpha x_{\pi(m_1-k+\alpha)} 
	+ \frac{q}{2} \lambda_k x_{\pi(1)} \notag \\
	&\quad + \frac{q}{2} \lambda_{k+1} y_{\sigma(1)} \Bigg)
	\bigg|_{\bm{z}=\bm{\lambda}_\gamma}, \lambda \in \{0, 1, \dots, 2^{k+1}-1\}.
\end{align}

When \(n_2 = 0\), we construct the array \(\boldsymbol{A}^\lambda\) by replacing \(y_{\sigma(n_2)}\) with \(\lambda_{k+1}\) in \(f|_{\bm{z}=\bm{\lambda}_\gamma}\).


\emph{Theorem 3:} The array set \(\mathcal{A} = \big\{\boldsymbol{A}^0, \boldsymbol{A}^1, \dots, \boldsymbol{A}^{2^{k+1}-1} \big\}\) generated by Construction 3 forms a
\[ \big( 2^{k+1}, 2^{m-1} + \sum_{\alpha=1}^{k-1} d_\alpha 2^{\pi(m_1-k+\alpha)-1} + d_0 2^v, 11 \cdot 2^{n-4}, S \big)\]-SGCAS, where \(d_\alpha, d_0 \in \{0,1\}\) and \(S = (2^\gamma-1) / {2^\gamma}\).
\begin{IEEEproof}
	The proof follows by an argument parallel to that of Theorem 1, with the column index summation ranges adjusted from \(3\cdot 2^{n-2}\) to \(11\cdot 2^{n-4}\). The critical shifts in case 3 change accordingly, and the summation over the relevant column index variables still evaluates to zero in each subcase.
\end{IEEEproof}

 \begin{figure} [!t]
	\centering
	\includegraphics[width=2.5in]{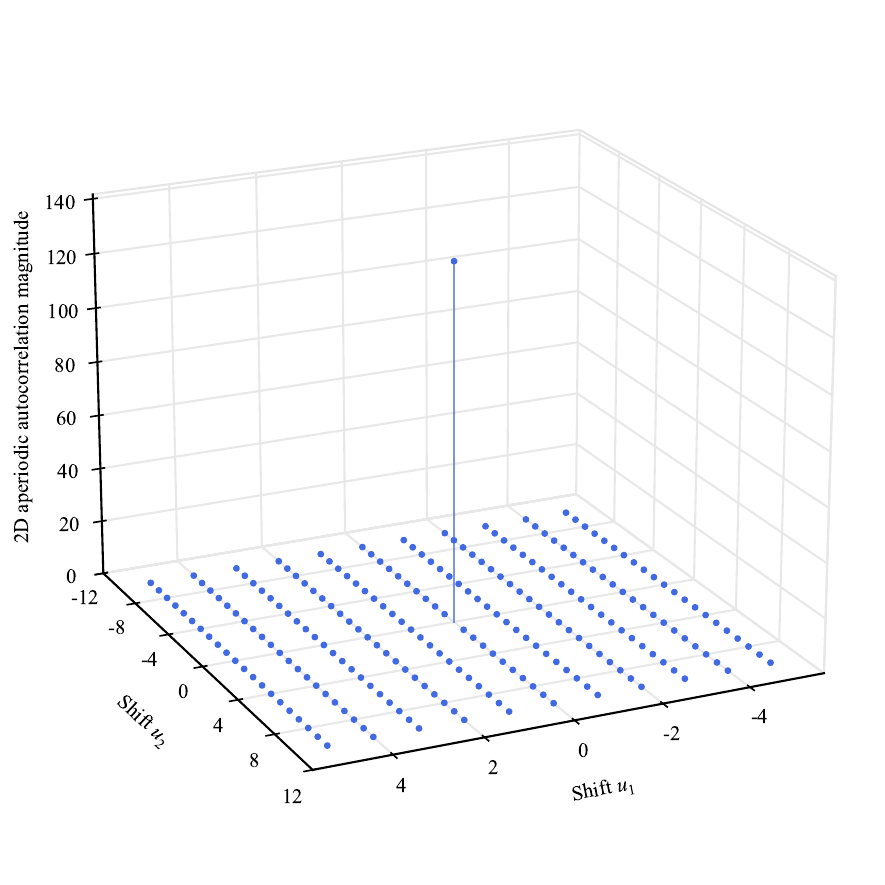} 
	\caption{The sum of the 2D aperiodic autocorrelations of all arrays in Example 5.}
	\label{fig:AACF3}
\end{figure}

\emph{Example 5:} Take \( q =4 \), \( m = 3 \), \( n = 4 \), \( k=1 \), \( v =1 \) and \( \gamma= 1 \), then \(P_1=\{1\}\) and \(\bm{z}=(x_1)\). Let \(\pi = \{2,3\}\). Based on construction 3, let us consider \( \boldsymbol{A}^\lambda = (3x_3+\lambda_2(\bar{y}_1 \bar{y}_3 (\bar{y}_2 - y_4)(2x_3 - 1)+2x_3+2y_1)- y_2 y_3 (1 + y_1) + \bar{y}_2 (y_1 \bar{y}_4 + y_4) + 2\bar{y}_1 (y_2 \bar{y}_4 + y_3)+x_3\bar{y}_1 (2\bar{y}_2 y_4 + 2y_2 \bar{y}_3 - 1) + 2\lambda_1x_2) |_{\bm{z}=\bm{\lambda}_1}\). Setting \(d_0=1\), then the array set  \( \mathcal{A} = \{\boldsymbol{A}^0, \boldsymbol{A}^1, \boldsymbol{A}^2, \boldsymbol{A}^3\} \) forms a \( (4, 6, 11, 1/2) \)-SGCAS. Fig.~4. shows the sum of aperiodic autocorrelations of all arrays. 

\begin{figure} [!t]
	\centering
	\includegraphics[width=2.5in]{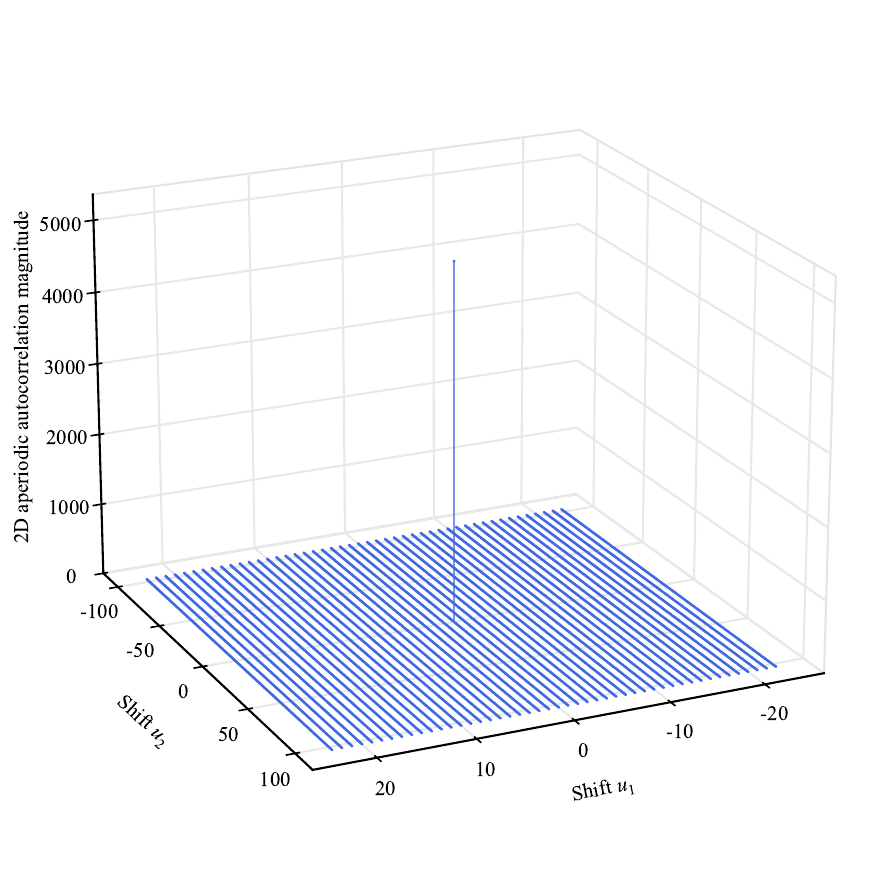} 
	\caption{The sum of the 2D aperiodic autocorrelations of all arrays in Example 6.}
	\label{fig:AACF4}
\end{figure}

\emph{Construction 4:} (Column Length \(13 \cdot 2^{n-4}\))

	Let \( n \geq 4 \) and \(n_1=n-4\). 
	
	When  \( n_2 > 0 \), let \(f|_{\bm{z}=\bm{\lambda}_\gamma}\) denote a 2D RGBF over \(\mathbb{Z}_q\) given by
	\begin{align}
		&f|_{\bm{z}=\bm{\lambda}_\gamma} \notag \\ &= \Big(f_1+\frac{q}{4}y_{\sigma(n_2)}({y}_{n-3}+2\bar{y}_{n-3}y_{n-2}+2y_{n-1}y_{n}+2x_m) \notag \\ &\quad + \frac{q}{4}x_m\big((2y_{\sigma(n_2)}-1)(\bar{y}_{n-1}-y_n)\bar{y}_{n-3}\bar{y}_{n-2} +2\bar{y}_{n-3}\big) \notag \\ &\quad +\frac{q}{4}y_{n-3}(y_{n-2}+2y_{n-1}+2y_n)+\frac{q}{2}y_{n-1}\bar{y}_{n-2}\notag \\ &\quad -\frac{q}{4}y_{n-1}y_{n}\Big) \Big|_{\bm{z}=\bm{\lambda}_\gamma}.
	\end{align}
Then the array \(\boldsymbol{A}^\lambda\) can be defined as
\begin{align}
	\boldsymbol{A}^\lambda =
	&\Bigg( \boldsymbol{f} + \frac{q}{2} \sum_{\alpha=1}^{k-1} \lambda_\alpha x_{\pi(m_1-k+\alpha)} 
	+ \frac{q}{2} \lambda_k x_{\pi(1)} \notag \\
	&\quad + \frac{q}{2} \lambda_{k+1} y_{\sigma(1)} \Bigg)
	\bigg|_{\bm{z}=\bm{\lambda}_\gamma}, \lambda \in \{0, 1, \dots, 2^{k+1}-1\}.
\end{align}

When \(n_2=0\), the array \(\boldsymbol{A}^\lambda\) is obtained by substituting \(\lambda_{k+1}\) for \(y_{\sigma(n_2)}\) in \(f|_{\bm{z}=\bm{\lambda}_\gamma}\). 

\emph{Theorem 4:}
The array set \(\mathcal{A} = \big\{\boldsymbol{A}^0, \boldsymbol{A}^1, \dots, \boldsymbol{A}^{2^{k+1}-1} \big\}\) obtained from Construction 4 is a 
\[ \Big( 2^{k+1}, 2^{m-1} + \sum\limits_{\alpha=1}^{k-1} d_\alpha 2^{\pi(m_1-k+\alpha)-1} + d_0 2^v, 13 \cdot 2^{n-4}, S \Big)\]
-SGCAS, where \(d_\alpha, d_0 \in \{0,1\}\) and \(S = (2^\gamma-1) / {2^\gamma}\). 

\begin{IEEEproof}
	The proof proceeds by reasoning analogous to that of Theorem~1. Only the values of the critical shifts in Case~3 need to be adjusted according to the change in column length, and the summation remains zero for each nonzero shift.
\end{IEEEproof}

\emph{Example 6:} Set \( q = 4 \), \( m = 5 \), \( n =7 \), \( k=2 \), \( v = 2 \) and \( \gamma= 2 \). Choose \(P_1=\{2\}\) and \(P_2=\{3\}\), then \(\bm{z}=(x_2,y_3)\).
Let \( \pi = \{1,4,3,5\} \) and \( \sigma=\{2,1\} \). Following construction 4, we consider \(f|_{\bm{z}=\bm{\lambda}_2}=
2(x_1 x_4+y_2y_1) + 3y_1 + y_1 (y_4 + 2\bar{y}_4 y_5 + 2y_6 y_7+2x_5) + x_5 \left( (2y_1 - 1)(\bar{y}_6 - y_7)\bar{y}_4 \bar{y}_5  + 2\bar{y}_4\right) + y_4 (y_5 + 2y_6 + 2y_7) + y_6 (2\bar{y}_5 - y_7) \). 
Then \(\boldsymbol{A}^\lambda=(f + 2\lambda_1x_3 + 2\lambda_2x_1+2\lambda_3y_2) |_{\bm{z}=\bm{\lambda}_2}\), and hence
 \( \mathcal{A} = \{\boldsymbol{A}^0, \boldsymbol{A}^1, \dots, \boldsymbol{A}^{7}\} \) forms a \( (8, 24, 104, 3/4) \)-SGCAS by setting \(d_1=d_0=1\). The sum of the aperiodic autocorrelations for all arrays is illustrated in Fig.~5.
 
 \emph{Remark 1:} The additional terms appended to $f_1$ in 2D RGBFs $f|_{\bm{z}=\bm{\lambda}_\gamma}$ are designed based on 2D GCAPs with sizes of $2\times 3$, $2\times 5$, $2\times 11$, and $2\times 13$. To facilitate understanding of the additional terms, we list the arrays associated with the RGBFs $f|_{\bm{z}=\bm{\lambda}_\gamma}$ proposed by Constructions~1--4 in Table~I.
 Taking Construction~1 as an example, the RGBF $f|_{\bm{z}=\bm{\lambda}_\gamma}$ can be expressed as the Hadamard product of $I_1$ and a $2\times 3$ block matrix with blocks \(E\), \(F\), \(G\), and \(H\). The arrangement of these blocks depends on the difference between the quaternary arrays corresponding to \(J_1\) and \(I_1\). Specifically, the array associated with the term \(\frac{q}{2}\bar{x}_my_n-\frac{q}{4}x_{m}y_{n-1}\) is
 \[\begin{bmatrix}
 	0 & 0 & \frac{q}{2}  \\
 	0 & -\frac{q}{4} & 0 
 \end{bmatrix},\]
 and the array corresponding to the term
   \(-\frac{q}{4}y_{\sigma(n_2)}(2x_{m}y_{n-1}+2y_n-y_{n-1}\bar{y}_n)\) is
  \[y_{\sigma(n_2)} \begin{bmatrix}
   	0 & \frac{q}{4} & -\frac{q}{2}  \\
   	0 & -\frac{q}{4} & -\frac{q}{2} 
   \end{bmatrix}.\]
 Moreover, the additional terms in Construction~2--4 can be analyzed in the same manner.

\begin{table*}[htbp]
	\centering
	\setlength{\extrarowheight}{4pt}
	\setlength{\arraycolsep}{2.8pt}
	\caption{THE ARRAYS ASSOCIATED WITH $f|_{\bm{z}=\bm{\lambda}_\gamma}$ AND THE ADDITIONAL TERMS IN CONSTRUCTIONS~1--4}
	\begin{threeparttable}
	\begin{tabular}{|c|c|} 
		\hline
		\multirow{2}{*}[-2.3ex]{Construction 1}& 
		$ \left[
		\begin{array}{*{3}{c}}
			\boldsymbol{E} & \boldsymbol{F} & -\boldsymbol{G} \\
			\boldsymbol{E} & -\junit\boldsymbol{H} & \boldsymbol{G} 
			 \end{array} \right] $ \\
		\cline{2-2} & 
		$ \boldsymbol{I}_1= \left[
	\begin{array}{*{3}{c}}
		1 & 1 & -1 \\
		1 & -\junit & 1
	\end{array} \right],
	\boldsymbol{J}_1=\left[
	\begin{array}{*{3}{c}}
	1 & \junit & 1 \\
		1 & -1 & -1 
	\end{array} \right] $ \\
		\hline
		\multirow{2}{*}[-2.3ex]{Construction 2} &
		$\left[
		\begin{array}{*{5}{c}}
			\junit \boldsymbol{E} & \junit \boldsymbol{H} & \boldsymbol{E} & -\boldsymbol{H} & \boldsymbol{G} \\
			-\boldsymbol{E} & -\junit\boldsymbol{F} & \boldsymbol{G} & \boldsymbol{F} & -\junit\boldsymbol{G}
		\end{array}
		\right] $ \\
		\cline{2-2}
			&	$ \boldsymbol{I}_2= \left[
		\begin{array}{*{5}{c}}
			\junit & \junit & 1 & -1 & 1 \\
			 -1 & -\junit & 1 & 1 & -\junit 
		\end{array} \right], 
		\boldsymbol{J}_2=\left[
		\begin{array}{*{5}{c}}
			 \junit & 1 & 1 &\junit &-1 \\
		 -1 & 1 & -1 & \junit  & \junit 
		\end{array} \right] $ \\
		\hline
		\multirow{2}{*}[-2.3ex]{Construction 3} &
		$
		\left[
		\begin{array}{*{11}{c}}
			\boldsymbol{E} & \junit \boldsymbol{H} & -\boldsymbol{F} & \boldsymbol{H} & -\boldsymbol{F} & \junit\boldsymbol{H} & -\junit\boldsymbol{F} & -\boldsymbol{H} & \junit\boldsymbol{F} & \junit\boldsymbol{H} & \boldsymbol{G} \\
			-\boldsymbol{E} & \boldsymbol{F} & -\boldsymbol{H} & -\junit\boldsymbol{F} & \boldsymbol{H} & \boldsymbol{F} & \junit\boldsymbol{H} & \junit\boldsymbol{F} & \junit\boldsymbol{H} & \boldsymbol{F} & \boldsymbol{G}
		\end{array}
		\right]
		$ \\
	\cline{2-2}
		&	$ \boldsymbol{I}_3= \left[
		\begin{array}{*{11}{c}}
			1 & \junit & -1 & 1 & -1 & \junit & -\junit& -1 & \junit & \junit&1 \\
			-1 & 1 & -1 & -\junit & 1 & 1 & \junit & \junit & \junit & 1 & 1
		\end{array} \right],
		\boldsymbol{J}_3=\left[
		\begin{array}{*{11}{c}}
			1 & 1 & -\junit & -\junit & -\junit & 1 & 1 & \junit & -1 & 1 & -1 \\
			-1& \junit & \junit & 1 &-\junit& \junit & 1 & -1 & 1 & \junit & -1
		\end{array} \right] $ \\
		\hline
	\multirow{2}{*}[-2.3ex]	{Construction 4} &
		$
		\left[
		\begin{array}{*{13}{c}}
			\boldsymbol{E} & \boldsymbol{F} & \boldsymbol{G} & \junit\boldsymbol{F} & -\boldsymbol{E} & \boldsymbol{F} & \boldsymbol{G} & -\junit\boldsymbol{F} & \boldsymbol{E} & -\boldsymbol{F} & \boldsymbol{G} & -\junit\boldsymbol{F} & \junit\boldsymbol{G} \\
			\junit\boldsymbol{E} & \boldsymbol{H} & -\boldsymbol{E} & \junit\boldsymbol{H} & \boldsymbol{G} & \boldsymbol{H} & -\boldsymbol{E} & -\junit\boldsymbol{H} & -\boldsymbol{G} & -\boldsymbol{H} & -\boldsymbol{E} & -\junit\boldsymbol{H} & \boldsymbol{G}
		\end{array}
		\right]
		$ \\
		\cline{2-2}
		&
		$ \boldsymbol{I}_4= \left[
		\begin{array}{*{13}{c}}
			1 & 1 & 1 & \junit & -1 & 1 & 1 & -\junit & 1 & -1 & 1 & -\junit & \junit \\
			\junit & 1 & -1 & \junit & 1 & 1 & -1 & -\junit & -1 & -1 & -1 & -\junit & 1
		\end{array} \right],
		\boldsymbol{J}_4=\left[
		\begin{array}{*{13}{c}}
			1 & \junit & -1 & -1 & -1 & \junit & -1 & 1 & 1 & -\junit & -1 & 1 & -\junit \\
			\junit & -\junit & -1 & 1 & -1 & -\junit & -1 & -1 & 1 & \junit & -1 & -1 & -1
		\end{array} \right] $ \\
		\hline
	\end{tabular} 
  \begin{tablenotes}
  	\small
  	\item{Arrays \(\boldsymbol{E}=f_1|_{\bm{z}=\bm{\lambda}_\gamma}\), \(\boldsymbol{F}=(f_1+\frac{q}{4}y_{\sigma(n_2)})|_{\bm{z}=\bm{\lambda}_\gamma}\), \(\boldsymbol{G}=(f_1+\frac{q}{2}y_{\sigma(n_2)})|_{\bm{z}=\bm{\lambda}_\gamma}\), \(\boldsymbol{H}=(f_1-\frac{q}{4}y_{\sigma(n_2)})|_{\bm{z}=\bm{\lambda}_\gamma}\).}
  \end{tablenotes}
  \end{threeparttable}
\end{table*}
 
\emph{Remark 2:} For \(\gamma>0\), the constructed 2D SGCASs satisfy the two design requirements for OP matrices according to Lemma 2, and are therefore applicable to PCS with flexible sparsity. Conversely, setting \(\gamma=0\) in the above constructions implies \(S=0\), in which case the 2D SGCASs reduce to 2D GCASs, applicable only to FCS. Therefore, by selecting different values of \(\gamma\), the proposed constructions cover both FCS and PCS. 

\emph{Remark 3:} Taking \(n = 0\) and adding \(\frac{q}{2} \lambda_{k+1}x_m \) in the constructions of \(\boldsymbol{A}^r\) or setting \(m = 0\), the preceding theorems reduce to the one dimensional cases.

\emph{Corollary 1:} When \(n_2 > 0\), if the additional terms appended to $f_1$ are reduced to \(\frac{q}{2}y_{\sigma(n_2)}x_m\), the proposed constructions generate 2D SGCASs with array size \(\big(2^{m-1} + \sum_{\alpha=1}^{k-1} d_\alpha 2^{\pi(m_1-k+\alpha)-1} + d_0 2^v, 2^{n_1}\big)\). 
	\begin{IEEEproof}
	 The corollary follows by the same argument as Theorem 1, with the column dimension restricted to the first \(n_1\) variables. When \( u_1 > 0 \), \( u_2 = 0 \), and \( h_m \neq g_m\), let \(i'\) be the integer distinct from \(i\) only at the \(\sigma(n_2)\)-th bit. Then we can derive \(\xi^{a^{\lambda}_{h, i}-a^{\lambda}_{g, i}} + \xi^{a^{\lambda}_{h, i'}-a^{\lambda}_{g, i'}} = 0\).
	\end{IEEEproof}
	
\emph{Remark 4:} Table~II compares the proposed constructions with prior works. The proposed approaches directly construct 2D SGCASs with non-power-of-two array sizes in two dimensions, supporting more flexible parameter configurations for omnidirectional transmission under FCS and PCS. Unlike the indirect construction in \cite{Priyanshu2026},  where the array sizes is constrained by the set size, our direct constructions support more flexible array sizes for the same set size. Moreover, setting \(k=1\) yields 2D SGCASs with array size \((2^{m-1} +  d_0 2^v, l'2^{n_1})\) for \(l'=3,5,11,13\), which covers the results in \cite{Men2024} with richer parameter choices. Furthermore, by imposing constrains as shown in Corollary 1, our constructions can recover the results in \cite{Pai2026}  while providing additional available array sizes.
 
 \begin{table*}
 	\centering
 	\caption{COMPARISON WITH PREVIOUS WORKS}
 	\resizebox{\textwidth}{!}{
 		\begin{threeparttable}
 		\begin{tabular}{|c|c|c|c|}
 			\hline
 			Reference & Parameters & Based on & Note \\
 			\hline
 			\cite{Li2021} & \(\left(2, 2L_1, L_2, \frac{1}{2}\right)\) & GCAP of size \(L_1 \times L_2\) & \\
 			\hline
 			\cite{Priyanshu2026} & \( \left(Q, Q, Q-Q_1, \frac{2L}{Q}\right)\) &weighing matrices & \(Q=2(N+L), N=2^a10^b26^c,a,b,c \ge 0, 0 \le Q_1 
 			\le Q-2\) \\
 			\hline
 			\cite{Men2024} &  \(\left(2, 2^m, 10 \cdot 2^{n-4}, \frac{1}{2}\right)\) & \multirow{14}{*}{2D RGBFs} & \(n \geq 4\) \\
 			\cline{1-2} \cline{4-4}
 			\cite{Men2024} & \(\left(2, 2^m, 26 \cdot 2^{n-5}, \frac{1}{2}\right)\) & & \(n \geq 5\) \\
 			\cline{1-2} \cline{4-4}
 			\cite{Men2024} & \(\left(2, 10 \cdot 2^{m-4}, 26 \cdot 2^{n-5}, \frac{1}{2}\right)\) & & \(m \geq 4, n \geq 5\) \\
 			\cline{1-2} \cline{4-4}
 			\cite{Pai2026}& $\left(2^{k+1}, 2^{m-1}+\sum_{\alpha=1}^{k-1} d_\alpha 2^{m-k+\alpha-1}+d_02^v,  2^n, \frac{2^\gamma-1}{2^\gamma}\right)$ & & \(m,n >0, 0 \leq \gamma \leq k+1, 1\leq k < m, 0\leq v \leq m-k\) \\
 			\cline{1-2} \cline{4-4}
 			Theorem 1& \( \left( 2^{k+1}, 2^{m-1} + \sum_{\alpha=1}^{k-1} d_\alpha 2^{\pi(m_1-k+\alpha)-1} + d_0 2^v, 3 \cdot 2^{n-2}, \frac{2^\gamma-1}{2^\gamma} \right)\) & & \( m \ge m_1 >k \geq 1, n\geq 2, 0 \leq \gamma \leq k+1, 0\leq v \leq m-k\) \\
 			\cline{1-2} \cline{4-4}
 			Theorem 2& \( \left( 2^{k+1}, 2^{m-1} + \sum_{\alpha=1}^{k-1} d_\alpha 2^{\pi(m_1-k+\alpha)-1} + d_0 2^v, 5 \cdot 2^{n-3}, \frac{2^\gamma-1}{2^\gamma} \right)\) & & \(  m \ge m_1>k \geq 1, n\geq 3, 0 \leq \gamma \leq k+1, 0\leq v \leq m-k\) \\
 			\cline{1-2} \cline{4-4}
 			Theorem 3& \( \left( 2^{k+1}, 2^{m-1} + \sum_{\alpha=1}^{k-1} d_\alpha 2^{\pi(m_1-k+\alpha)-1} + d_0 2^v, 11 \cdot 2^{n-4}, \frac{2^\gamma-1}{2^\gamma} \right)\) & & \(  m \ge m_1>k \geq 1, n\geq 4, 0 \leq \gamma \leq k+1, 0\leq v \leq m-k\) \\
 			\cline{1-2} \cline{4-4}
 			Theorem 4& \( \left( 2^{k+1}, 2^{m-1} + \sum_{\alpha=1}^{k-1} d_\alpha 2^{\pi(m_1-k+\alpha)-1} + d_0 2^v, 13 \cdot 2^{n-4}, \frac{2^\gamma-1}{2^\gamma} \right)\) & & \(  m \ge m_1>k \geq 1, n\geq 4, 0 \leq \gamma \leq k+1, 0\leq v \leq m-k\) \\
 			\hline
 		\end{tabular}
 		 \begin{tablenotes}
 			\small
 			\item{\(L\) is an even positive integer.}
 		\end{tablenotes}
 		\end{threeparttable}
 	}
 \end{table*}

\section{Simulation results}
In this section, the performance of the proposed SGCAS-based precoding scheme is evaluated in a massive MIMO system from two perspectives: power radiation pattern and bit-error-rate (BER) performance.

A base station equipped with a \(25 \times 12\) URA is considered. The \((8, 25, 12, 1/2)\)-SGCAS constructed in Example 3 is adopted as the precoding matrices, with sparsity level \(S=1/2\). The power radiation pattern is shown in Fig.~6, which confirms that the proposed scheme achieves ideal omnidirectional transmission with constant power distribution across all directions.

\begin{figure} 
	\centering
	\includegraphics[width=2.5in]{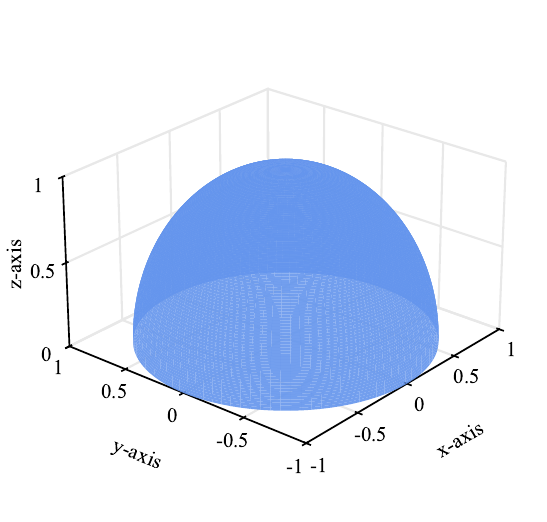} 
	\caption{Power radiation pattern of SGCAS-based precoding with a \(25 \times 12\) URA under PCS.}
	\label{fig:power}
\end{figure}

For BER evaluation, an \(8 \times 8\) orthogonal STBC is employed, given by
\begin{equation}
	S=
	\begin{bmatrix}
		s_0 & s_1 & s_2 & s_3 & s_4 & s_5 & s_6 & s_7 \\
		-s_1 & s_0 & s_3 & -s_2 & s_5 & -s_4 & -s_7 & s_6 \\
		-s_2 & -s_3 & s_0 & s_1 & s_6 & s_7 & -s_4 & -s_5 \\
		-s_3 & s_2 & -s_1 & s_0 & s_7 & -s_6 & s_5 & -s_4 \\
		-s_4 & -s_5 & -s_6 & -s_7 & s_0 & s_1 & s_2 & s_3 \\
		-s_5 & s_4 & -s_7 & s_6 & -s_1 & s_0 & -s_3 & s_2 \\
		-s_6 & s_7 & s_4 & -s_5 & -s_2 & s_3 & s_0 & -s_1 \\
		-s_7 & -s_6 & s_5 & s_4 & -s_3 & -s_2 & s_1 & s_0
	\end{bmatrix},\notag
\end{equation}
where each \(s_i\) denotes a binary phase shift keying modulated symbol, and maximum likelihood detection is performed at the receiver.

Two reference schemes are generated for comparison: eight \(25 \times 6\) binary random matrices with entries drawn from \(\{+1, -1\}\), and eight \(25 \times 6\) ZC-based matrices constructed from length-\(25\) and length-\(6\) ZC sequences following \cite{Li2021}. For fair comparison under PCS, zeros are inserted into both reference schemes at the zero positions of the SGCAS.

As shown in Fig.~7, the proposed SGCAS-based scheme under PCS achieves BER performance nearly identical to that of the dense GCAS-based scheme under FCS, confirming that the introduced sparsity does not compromise the performance. Meanwhile, it significantly outperforms the random-matrix-based and ZC-based schemes under the same PCS conditions, owing to the ideal 2D aperiodic autocorrelation property that ensures constant received power. These results verify that the proposed constructions achieve omnidirectional transmission and superior BER performance, making them suitable for massive MIMO precoding under both FCS and PCS.

\begin{figure}[!t]
	\centering
	\includegraphics[width=2.5in]{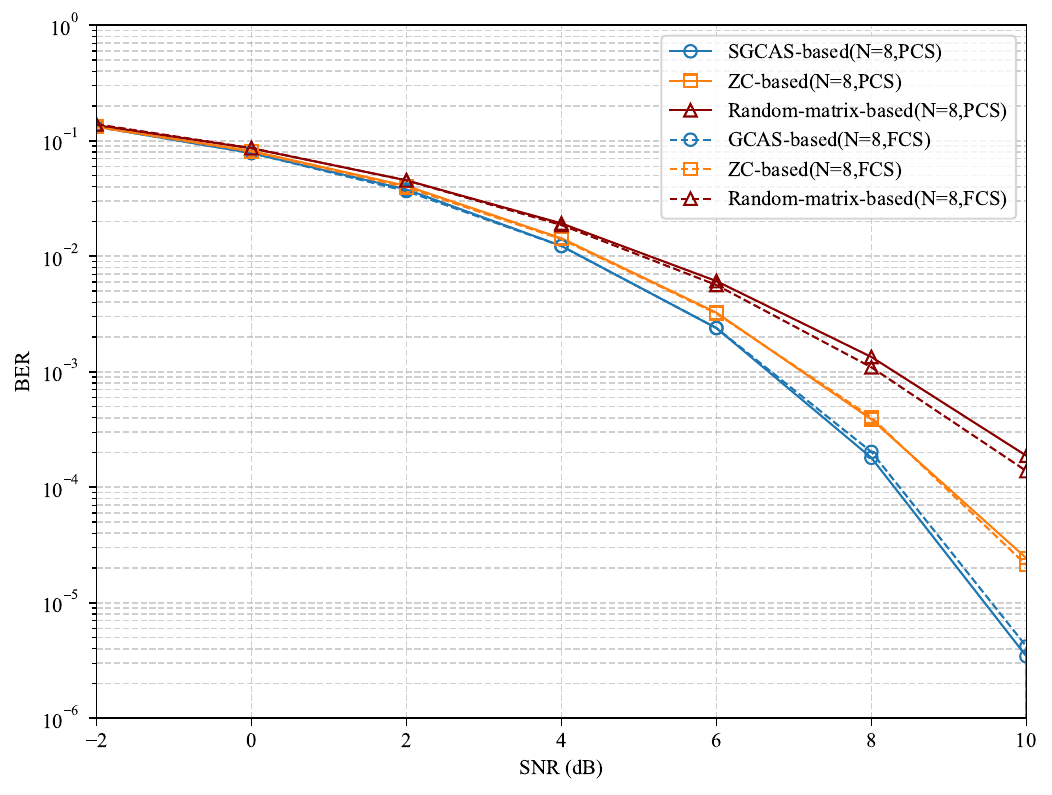} 
	\caption{BER performance of distinct precoding schemes for a \(25 \times 12\) URA under FCS and PCS.}
	\label{fig:BER}
\end{figure}

\section{Conclusion}
This paper has proposed four direct construction frameworks for 2D SGCASs based on 2D RGBFs. Unlike most existing direct constructions that constrain at least one dimension to an exact power of an integer, the proposed frameworks generate 2D SGCASs with non-power-of-two sizes in both dimensions, with row length \(L_1 = 2^{m-1} + \sum_{\alpha=1}^{k-1} d_\alpha 2^{\pi(m_1-k+\alpha)-1} + d_0 2^v\), and column lengths from the families \(3\cdot 2^{n-2}\), \(5\cdot 2^{n-3}\), \(11\cdot 2^{n-4}\), and \(13\cdot 2^{n-4}\), significantly enhancing flexibility for diverse URA configurations. By tuning the restricted parameter \(\gamma\), the constructions unify applicability to both FCS (when \(\gamma=0\), degenerating to dense GCASs) and PCS (when \(\gamma>0\), with tunable sparsity \((2^\gamma-1)/2^\gamma\)). Simulations confirm that the proposed SGCAS-based precoding achieves ideal omnidirectional radiation and superior BER performance under both architectures.

\section*{Acknowledgments}
Weiqiong Wang is supported by the National Natural Science Foundation of China (No. 12271059) and the Natural Science
Basic Research Program of Shaanxi (No. 2026JC-YXQN-030).

\end{document}